# Depth-Domain Automatic Seismic-well Tying via Constrained Soft Dynamic Time Warping

**Cong Wang[1,2], Xuehua Chen[1,2*], Cong Niu[3], Yun Lin[3], Wei Jiang[1,2]**

(1. State Key Laboratory of Oil and Gas Reservoir Geology and Exploitation and the College of Geophysics, Chengdu 610059, China; 2. Chengdu university of technology, Chengdu 610059, China; 3. CNOOC Research Institute Co., Ltd., Beijing 100028, China

E-mail: wangcong@stu.cdut.edu.cn)

## ABSTRACT

Seismic-well tying serves as a fundamental bridge between well-log and seismic data, yet depth-domain implementations face two difficulties: the depth-varying nature of seismic wavelets, and the over-warping behavior of conventional dynamic time warping under noise. To address these issues, we introduce an automatic depth-domain tying framework that avoids manual point-by-point picking. It combines depth-variant wavelet synthesis with subsequence matching by constrained soft dynamic time warping. The synthesis method accurately captures this depth-varying nature via a nonstationary convolution formulation, while the matching method augments the cost function with a depth dimension and restricts the accumulated cost matrix with a diagonal band to reduce the computational search space. The soft-minimum operator and depth constraint ensure robust subsequence matching in long seismic traces. The workflow operates with a few physically meaningful parameters and no per-dataset retuning beyond minor well-specific adjustments. Both synthetic and field tests confirm that the proposed framework maintains robust matching accuracy under challenging conditions. In particular, updating the depth-domain wavelet yields even higher-accuracy tying results, demonstrating the framework's practical viability for depth-domain seismic-well tying.

# 1. Introduction

Seismic-well tying is a fundamental step in reservoir prediction, seismic inversion, and structural interpretation. Its core task is to establish a precise mapping relationship between the depth domain, where well-log data reside, and the time domain (or depth domain) of seismic data. The quality of the tie directly affects the reliability of subsequent elastic parameter inversion and reservoir characterization (White and Simm, 2003). In depth-domain seismic data processing, the vertical heterogeneity of subsurface velocity causes seismic wavelets to exhibit significant depth-variant characteristics during propagation (Zhang and Deng, 2018; Zhang et al., 2022; Cai et al., 2024). The conventional one-dimensional constant-wavelet convolution model, whether in the time or depth domain, cannot accurately describe such complex subsurface responses.

Current automatic seismic-well tying methods can be broadly classified into three categories. The first category is based on cross-correlation, which estimates time shifts by computing global or local cross-correlation between near-well seismic traces and synthetic traces (Hale, 2006; Hale, 2009). However, the choice of window size significantly affects result stability, and these methods struggle to handle time-varying displacement fields. The local similarity scan (LSS) method (Fomel, 2007; Fomel and Jin, 2009) computes local similarity attributes via least-squares inversion, reducing the dependence on window selection. Nevertheless, the resulting displacement field is relatively smooth, making residual time shifts difficult to eliminate. The second category is based on dynamic time warping (DTW), which searches for an optimal warping path in the accumulated cost matrix through dynamic programming to achieve nonlinear alignment between two sequences. DTW was originally proposed by Sakoe and Chiba (1978) for speech recognition and later introduced to general time-series analysis by Berndt and Clifford (1994). Subsequently, Herrera and van der Baan (2012; 2014) introduced DTW to seismic-well tying, and Hale (2013) further proposed constrained DTW and its application to seismic image registration. Building on this, Muñoz and Hale (2015) extended DTW to simultaneous multi-well tying, jointly optimizing the time-depth relationships and wavelet estimation for multiple wells to improve the consistency and lateral continuity of the tying results. Wu and Caumon (2017) proposed a simultaneous multi-well tying method based on flattened synthetic traces, using stratigraphic flattening to align the relative time-depth relationships of multiple wells, addressing the lateral inconsistency caused by independent per-well tying from a different perspective. Cai et al. (2022, 2023) further applied DTW to nonstationary seismic-well tying, iteratively updating time-shift corrections and velocity models while estimating time-varying wavelets segment by segment to explicitly handle the non-stationarity of wavelet propagation, though their method was still performed in the time domain. Niu et al. (2024) introduced constrained dynamic warping to depth-domain seismic-well tying, directly matching depth-domain well data with seismic data using a maximum-stretch depth constraint, thereby avoiding the error accumulation caused by domain conversion. Beyond warping-based tying, seismic attributes have been used as soft data to bridge the scale gap between well logs and seismic data (Stright et al., 2009) and to drive unsupervised or semi-supervised facies clustering (Hashemi et al., 2017). These attribute-based approaches inspired the incorporation of geological information into the matching cost. Jahanjooy et al. (2025) augmented the DTW cost function with fuzzy acoustic-impedance properties to reduce over-warping and improve geological consistency. However, classical DTW employs a minimum operator, which is sensitive to noise and cannot automatically locate the optimal matching segment. The third category is based on artificial intelligence (AI), using deep neural networks to directly learn matching relationships from data. Wu et al. (2022) proposed an automatic tying algorithm combining convolutional neural networks (CNNs) with variable-size window resampling. Di and Abubakar (2023) used self-supervised learning for automatic extraction of seismic-well features. Santos et al. (2024) employed MLP neural networks to directly predict accurate wavelets from seismic traces to enhance tying quality. Li Qinzhao et al. (2025) constructed a CNN-GRU network constrained by cross-correlation to directly predict time corrections, achieving results comparable to or better than manual tying in tests on 30 wells. Li et al. (2025) proposed the Cascaded Matching Optimization (CMO) method, which combines coarse correction via LSS with fine correction via DTW in a two-stage strategy to balance alignment accuracy and waveform fidelity.

In summary, existing automatic seismic-well tying methods have made significant progress in their respective application scenarios, but they are primarily designed for time-domain seismic data and still face several core challenges when migrating to the depth domain. First, the depth-domain wavelet waveform varies continuously with the velocity variation across subsurface strata; the generation of synthetic traces must account for the nonstationary convolution effects of depth-variant wavelets, rendering methods based on the conventional time-invariant wavelet assumption inapplicable. Second, when the synthetic trace is much shorter than the near-well seismic trace, the optimal matching subsequence must be automatically located within a long sequence, where classical global alignment strategies suffer from performance degradation. Furthermore, the minimum operator in classical DTW is sensitive to noise, prone to producing erroneous alignments under low signal-to-noise ratios, and lacks explicit constraints on the physical continuity of depth, which may lead to geologically unreasonable jumpy matching.

To address these challenges, we propose a depth-domain seismic-well tying method based on soft-DTW (Cuturi and Blondel, 2017). We first derive the depth-variant wavelet synthesis method for the depth domain, which accurately simulates the depth-varying wavelet waveform through equivalent depth transformation and nonstationary convolution theory. Building on this, we incorporate depth information as a second feature dimension into the pairwise alignment cost. Unlike the fuzzy acoustic-impedance features used in Jahanjooy et al. (2025), the depth coordinate provides a direct physical constraint on the alignment path. We then combine subsequence matching with a diagonal constraint band to develop the subsequence diagonal-constrained soft-DTW method (sub-DCsoft-DTW). This method can automatically locate the optimally matching subsequence of the synthetic trace within the seismic trace, and construct a smooth depth mapping path through anchor-point extraction and piecewise cubic Hermite interpolating polynomial (PCHIP) interpolation, thereby achieving high-precision automatic depth-domain seismic–well tying.

## 2. Methodology

### *2.1. Depth-Variant Wavelet Synthesis*

In depth-domain seismic record synthesis, the seismic wavelet varies continuously with propagation depth—a critical limitation that the conventional constant-wavelet convolution model cannot adequately capture. To address this, we derive an equivalent depth transformation from the velocity field, which maps a wavelet defined in a constant reference-velocity medium onto a depth-variant waveform, and incorporate nonstationary convolution theory to accurately generate depth-domain synthetic traces. In the one-dimensional case, when a seismic wavelet propagates through the subsurface, the relationship between its travel time and depth, accounting for two-way travel time, is given by:

$$t(h) = \int_{h_0}^{h} \frac{2}{\mathbf{v}(x)} dx + t(h_0) \tag{1}$$

where $t$ is the two-way travel time of the seismic wavelet, $h$ is the propagation distance, $\mathbf{v}(x)$ is the velocity field varying with depth $x$, and $t(h_0)$ is the time at the initial position $h_0$ of the wavelet, which we conventionally set to zero. To eliminate the amplitude scaling differences caused by velocity variations, we introduce a constant reference velocity ($v_c$). Accounting for two-way travel time, the distance-time relationship in a constant-velocity medium, $t(h_c) = 2h_c/v_c$, yields:

$$t(h_c) = \frac{2h_c}{v_c} \tag{2}$$

Let $t(h_c) = t(h)$, the equivalent depth $h_c$ is:

$$h_c(h) = \int_{h_0}^{h} \frac{v_c}{\mathbf{v}(x)} dx \tag{3}$$

Then, the depth-domain seismic wavelet ($\mathbf{w_c}$) in an arbitrary velocity medium can be expressed by the seismic wavelet ($\mathbf{w_c}$) in a constant-velocity medium as:

$$\mathbf{w}(h) = \mathbf{w_c}\left(h_c(h)\right) = \mathbf{w_c}\left(\int_{h_0}^{h} \frac{v_c}{v(x)} dx\right) \tag{4}$$

Eq. (4) demonstrates that the depth-variant wavelet is essentially realized through a position mapping driven by the velocity field, transforming the reference wavelet in a constant-velocity medium into a depth-variant form adapted to the velocity field. In this study, we select a time-domain Ricker wavelet with a dominant frequency of 30 Hz as the reference wavelet (as shown in Fig. 1a). In a medium with a constant velocity of 3000 m/s, the depth-domain seismic wavelet is uniformly distributed along the depth direction (Fig. 1b). However, when the subsurface velocity varies (Fig. 1c), the wavelet presents depth-variant characteristics (Fig. 1d) and broadens as the velocity increases, causing the waveform and phase to evolve along the depth direction in response to changes in the medium velocity.

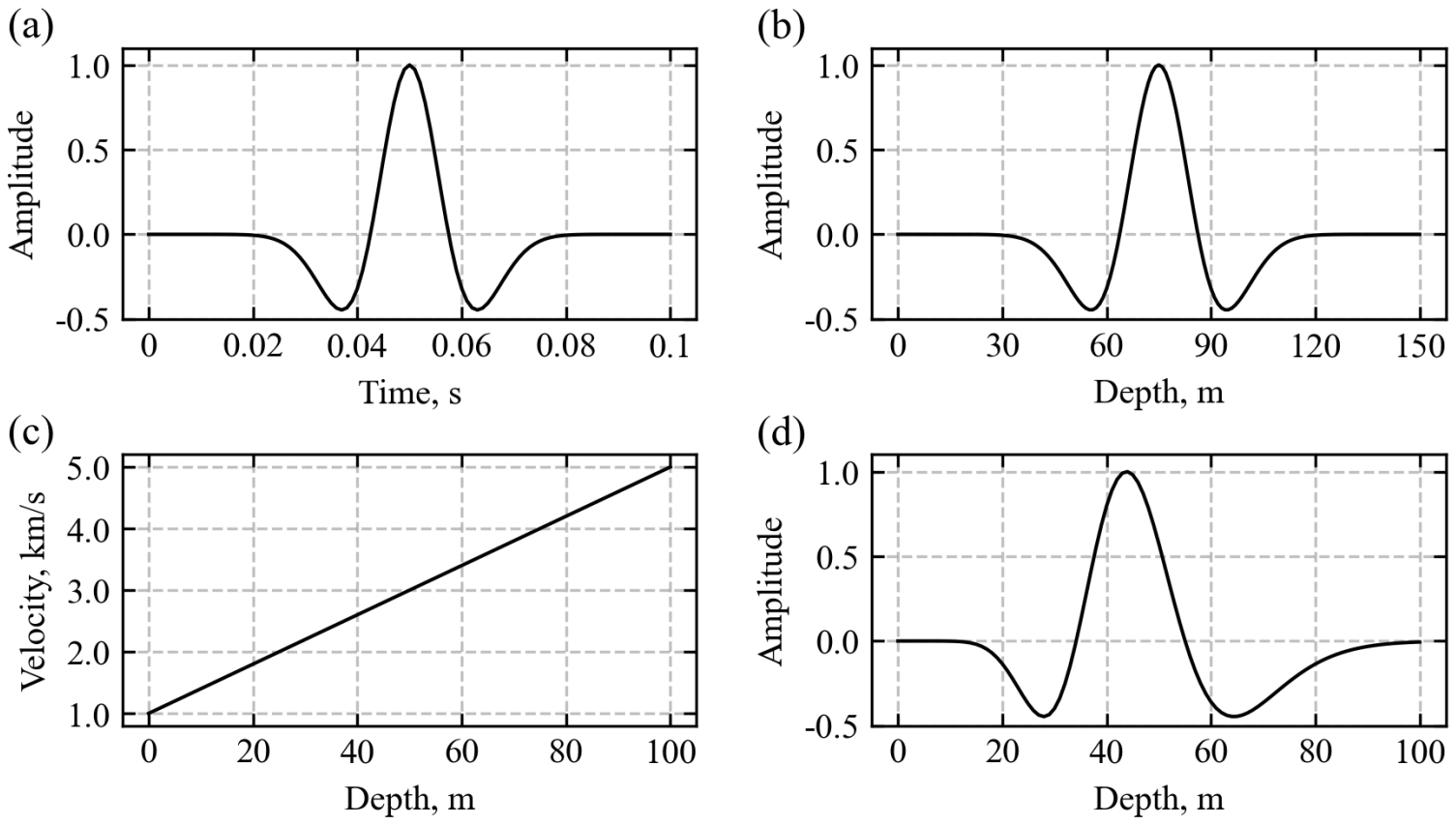

Fig. 1. Construction of depth-variant wavelets. (a) Time-domain Ricker wavelet; (b) Depth-domain wavelet in a constant-velocity medium; (c) Velocity field; (d) Depth-variant wavelet

Combining the non-stationary convolution method (Margrave, 2011), the depth-domain seismic record is written as:

$$\mathbf{S}(h) = \int_{-\infty}^{\infty} \mathbf{W}(h-\eta, h) \times \mathbf{r}(\eta) d\eta \tag{5}$$

where W denotes the depth-variant wavelet matrix in the depth domain, given by:

$$\mathbf{W}(h-\eta, h) = \mathbf{w_c}\left( \int_{h}^{h-\eta} \frac{v_c}{\mathbf{v}(x)} dx \right) \tag{6}$$

To simplify the above equation, we define the synthetic seismic record method proposed in this paper as the depth-variant wavelet synthesis (DVWS), denoted as:

$$\mathbf{S} = w_c \,\tilde{*}\, \mathbf{r} \tag{7}$$

To quantitatively and intuitively demonstrate the advantage of the proposed DVWS over the traditional nonstationary convolution model (NSC, Zhang and Deng, 2018; Cai et al., 2024), we designed a comparative test using the wavelet (Fig. 1b) and a step-like velocity model (Fig. 2a). As shown in Fig. 2c and Fig. 2e, the traditional NSC constructs the depth-variant wavelets (Fig. 2c) by independently stretching or compressing the basic wavelet solely based on the local velocity at each depth. This local strategy ignores the physical continuity of the wavelet along the depth direction. At sharp velocity interfaces, the stretching factor changes drastically between adjacent depths, leading to significant phase and waveform discontinuities in the constructed depth-variant wavelets at the interfaces (at 0.25, 0.5, and 0.75 km in Fig. 2c), resulting in lower accuracy of the synthetic seismogram. In contrast, the proposed DVWS constructs the depth-variant wavelets (Fig. 2b) via a continuous equivalent-depth integral transformation (Eq. 4). This continuous mapping mechanism ensures a smooth evolution of the wavelet across the entire velocity field, strictly maintaining phase and amplitude continuity even at sharp interfaces. The comparison results (Fig. 2d and Fig. 2e) show that the synthetic trace generated by DVWS perfectly matches the theoretical result of the Phase-Shift (PS) method based on the one-way wave equation (NCC = 1.00), whereas the NSC synthetic trace suffers from phase mismatches with a lower NCC of 0.88. This validates that it provides a more rigorous and physically continuous forward modeling basis for subsequent depth-domain matching.

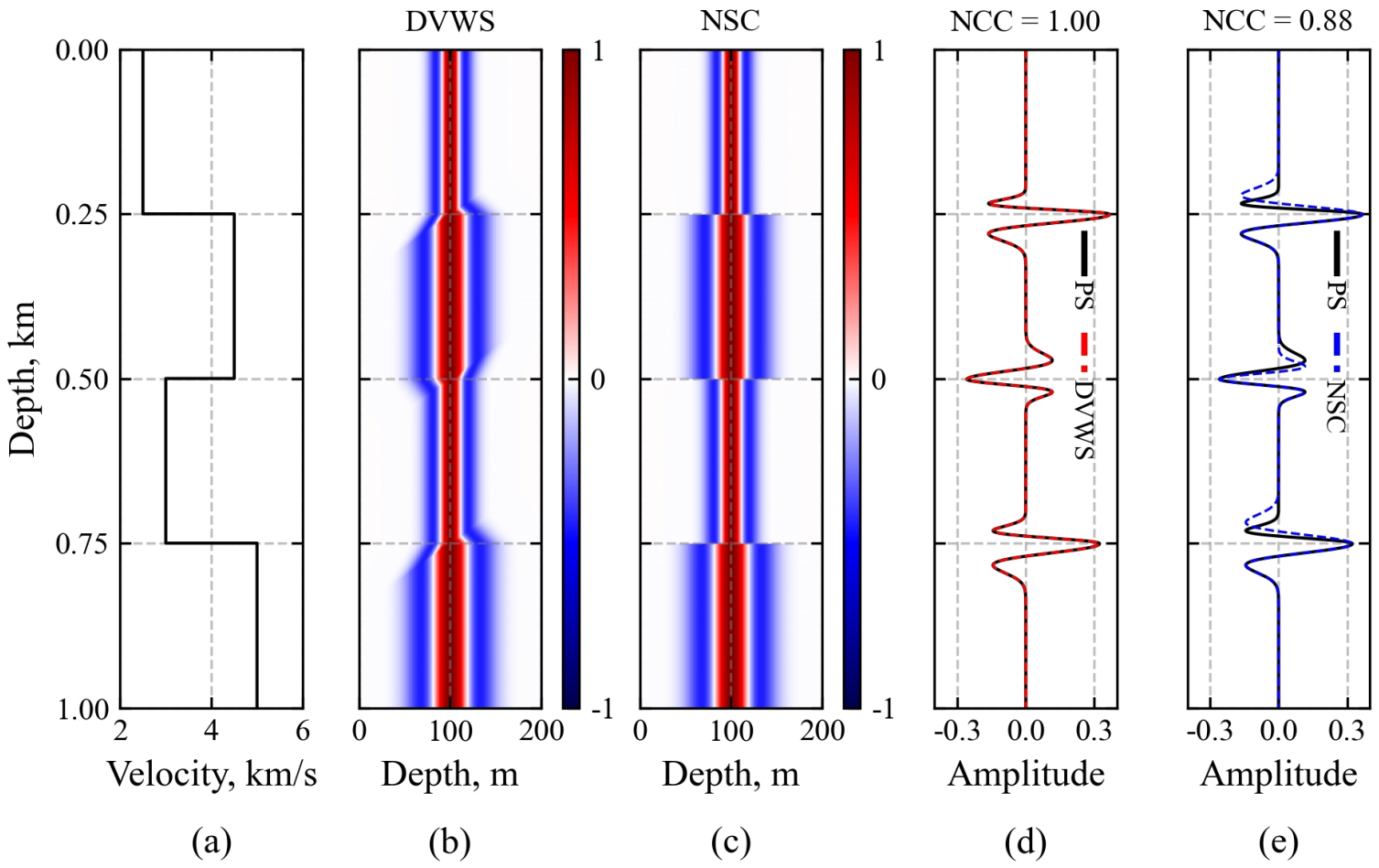

Fig. 2 Forward synthesis comparison using a step-like velocity model. (a) velocity model. (b) depth-variant wavelets constructed by DVWS. (c) depth-variant wavelets constructed by traditional NSC (Zhang and Deng, 2018; Cai et al., 2024). (d) synthetic traces of DVWS and the theoretical PS result. (e) synthetic traces of NSC and the theoretical PS result.

## *2.2. Subsequence Diagonal-Constrained soft-DTW*

DTW has been extensively applied in seismic-well ties. However, traditional DTW employs a minimum operator to compute the accumulated cost, rendering it susceptible to noise and local disturbances and prone to forcing unnatural alignments. To overcome these issues, we employ the soft-DTW, which fundamentally substitutes the minimum with a soft-minimum. The soft-minimum is defined as follows (Cuturi and Blondel, 2017):

$$\text{softmin}_{\gamma}(a,b,c) = -\gamma \log\left(e^{-a/\gamma} + e^{-b/\gamma} + e^{-c/\gamma}\right) \tag{8}$$

where $\gamma$ is the smoothing parameter: as $\gamma$ to 0, soft-minimum degenerates to the minimum; a larger $\gamma$ makes the contributions of the three candidate paths more uniform, enhances the smoothness of the gradient, and naturally guides the model to focus on more reasonable alignment paths, thereby improving the robustness of the matching. The recurrence formula for the accumulated cost matrix ($\mathbf{D}$) based on soft-minimum is given by:

$$
\begin{aligned}
\mathbf{D}(i,j) = {} & \mathbf{C}(i,j) \\
& + \mathrm{softmin}_{\gamma}\left(\mathbf{D}(i-1,j), \mathbf{D}(i,j-1), \mathbf{D}(i-1,j-1)\right)
\end{aligned}
\tag{9}
$$

where $\mathbf{C}$ is the local cost matrix. Let $a = \mathbf{D}(i-1,j)$, $b = \mathbf{D}(i,j-1)$ and $c = \mathbf{D}(i-1,j-1)$ represent the accumulated costs from the above, left, and diagonal directions, respectively. We simultaneously calculate the gradient weights ($\mathbf{q}$) of each precursor for soft-minimum:

$$
\begin{cases}
\mathbf{q}^{0}(i,j) = \dfrac{e^{-a/\gamma}}{e^{-a/\gamma} + e^{-b/\gamma} + e^{-c/\gamma}} \\
\mathbf{q}^{1}(i,j) = \dfrac{e^{-b/\gamma}}{e^{-a/\gamma} + e^{-b/\gamma} + e^{-c/\gamma}} \\
\mathbf{q}^{2}(i,j) = \dfrac{e^{-c/\gamma}}{e^{-a/\gamma} + e^{-b/\gamma} + e^{-c/\gamma}}
\end{cases}
\tag{10}
$$

where the superscripts 0, 1, and 2 of $\mathbf{q}$ denote the directions from above, left, and diagonal, respectively. The corresponding weights reflect the relative importance of the three candidate paths, thereby providing a gradient basis for the calculation of the soft alignment matrix. Traditional time-domain DTW matches only the amplitude values, because the time coordinate itself lacks stratigraphic significance—the two-way travel time of the same reflection interface can differ significantly between the synthetic record and the seismic trace. In the depth domain, however, both the well-log depth and the seismic depth directly correspond to the spatial locations of the strata. Industry standards require that the well-seismic depth deviation must not be excessively large; otherwise, it is considered an erroneous calibration. Therefore, in this paper, depth is directly incorporated as the second feature dimension into the matching calculation, leveraging the natural constraint of the depth coordinate to suppress large-scale offsets of the alignment path in the depth direction. Let the amplitude and depth of the short sequence (synthetic trace) be $\mathbf{S}_1$, $\mathbf{h}_1$, respectively, and the amplitude and depth of the long sequence (seismic trace) be $\mathbf{S}_2$, $\mathbf{h}_2$, respectively.

We define a weighted cost matrix that fuses amplitude and depth:

$$\mathbf{C}(i,j)=\left|\mathbf{S}_1(i)-\mathbf{S}_2(j)\right|+\lambda\left(\frac{\mathbf{h}_1(i)-\mathbf{h}_2(j)}{\sigma}\right)^2 \tag{11}$$

where $\mathbf{S}_1$ and $\mathbf{S}_2$ are the pre-processed and normalized amplitude sequences. $\lambda$ is the weight that controls the strength of the depth constraint relative to the amplitude term, and $\sigma$ is the depth scale that defines the magnitude of depth deviation regarded as significant. The quadratic depth term penalizes depth differences nonlinearly, exerting a strong constraint when the difference exceeds $\sigma$ to prevent excessive depth shifts. In seismic-well tying, the synthetic trace derived from well-log data is typically much shorter than the seismic trace, necessitating the automatic localization of the optimal matching segment within the long sequence. However, both conventional DTW and the soft-DTW are global alignment methods that require strict endpoint alignment, rendering them inapplicable to subsequence matching scenarios involving sequences of unequal lengths. To address this issue, we incorporate a subsequence matching strategy (Müller, 2007) into the soft-DTW, seeking the optimal subsegment $\mathbf{S}_2(a{:}b)$ within the long sequence that minimizes the soft-DTW distance to the short sequence $\mathbf{S}_1$:

$$(a*,b*)=\underset{a,b}{\operatorname{argmin}}\,\text{soft-DTW}\left(\mathbf{S}_1,\mathbf{S}_2(a:b)\right),1\le a\le b\le m \tag{12}$$

where $m$ is the length of $\mathbf{S}_2$. Exhaustively computing the soft-DTW distance for all possible combinations of start and end points ($a$, $b$) incurs a prohibitively high computational cost. To support subsequence matching, the first row of the accumulated cost matrix is initialized to contain only the local distance ($\mathbf{D}(1,j)=\mathbf{C}(1,j)$) without accumulating historical costs. The last row of this matrix corresponds to the accumulated cost curve for the subsequence matching. Consequently, Eq. (12) can be equivalently reformulated as finding the local minimum on this accumulated cost curve:

$$b*=\underset{b}{\operatorname{argmin}}\,\mathbf{D}(n,b),1\le b\le m \tag{13}$$

The starting point $a*$ is then obtained by backtracking through the soft alignment matrix $\mathbf{E}$. During the forward recursion, the weights at each position are stored. First, the $\mathbf{E}$ is initialized as a zero matrix, and the probability of the ending position is set to $\mathbf{E}(n, b*) = 1$, where $n$ is the length of $\mathbf{S}_1$. Then, the recursive accumulation proceeds in reverse order:

$$
\begin{cases}
\mathbf{E}(i-1,j)=\mathbf{E}(i-1,j)+\mathbf{E}(i,j)*\mathbf{q}^0(i,j) \\
\mathbf{E}(i,j-1)=\mathbf{E}(i,j-1)+\mathbf{E}(i,j)*\mathbf{q}^1(i,j) \\
\mathbf{E}(i-1,j-1)=\mathbf{E}(i-1,j-1)+\mathbf{E}(i,j)*\mathbf{q}^2(i,j)
\end{cases}
\tag{14}
$$

Finally, $\mathbf{E}$ serves as the soft alignment matrix, encoding the probability distribution over the alignment paths. Subsequently, a greedy backtracking strategy is employed to extract the alignment path: starting from the endpoint $(n, b*)$, it advances to the predecessor with the largest $E$ value among the three options until it first reaches the first row, where the corresponding column index $j$ is taken as the desired starting point $a*$. To further improve the computational efficiency of sub-soft-DTW in long-sequence matching, a diagonal constraint band (DC, Fig. 3b) is introduced. Unlike the traditional Sakoe-Chiba (SC, Fig. 3a) band (Sakoe and Chiba, 1978), which is designed for global alignment and restricts the path to a fixed width around the absolute index diagonal ($i=j$), it is unsuitable for subsequence matching. Because the optimal path for a subsequence match is inherently offset from $i=j$ by an unknown starting position, the SC band either truncates the valid path or loses its constraint if the width is set too large. To address this, the DC band is formulated as a parallelogram corridor. The valid grid points $(i,j)$ are constrained by:

$$
j+(dr-m)\leq i\leq j+(n-dl) \tag{15}
$$

where $n$ and $m$ are the lengths of the short and long sequences, respectively, and $dl$ and $dr$ are the tunable parameters defining the maximum allowable left and right offsets. This formulation allows the alignment path to start at any position in the long sequence while restricting the local stretching and compression within a parallel corridor. The recursive calculation is performed exclusively within this effective constraint region; grid points outside are directly assigned an infinite cost. As illustrated in Fig. 3b (with $n=200$ and $m=600$), a full-matrix evaluation requires 120,000 grid points. Even with a deliberately wide corridor setting ($dl=160$ and $dr=180$), the DC band reduces the valid computational area to 91,000 grid points, saving over 24% of the search space. With tighter, task-specific parameters, the reduction is even more significant while preserving the required alignment freedom. Combining the above designs, we call this method sub-DCsoft-DTW.

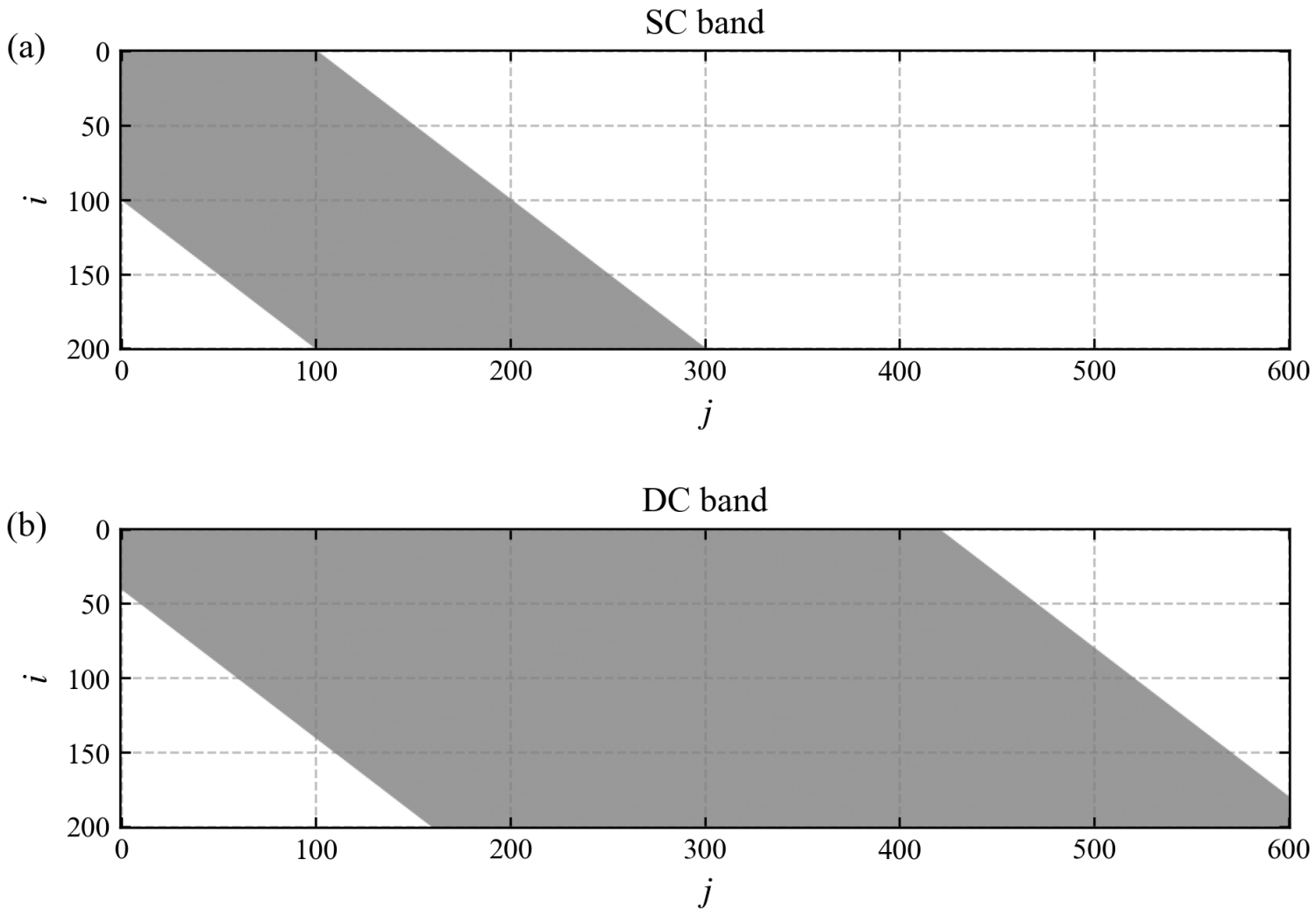

Fig. 3. Comparison of band constraints. (a) SC band. (b) DC band. Gray regions denote the valid area (value = 1), while white regions denote the excluded area (value = 0).

After obtaining the backtracking alignment path matrix $\mathbf{P} = \{(i_k, j_k)\} \in \mathbb{R}^{K \times 2}$ via the sub-DCsoft-DTW algorithm, the one-to-one matched points are extracted as anchor points to construct the control nodes for depth mapping, given by:

$$\mathbf{P}^{*} = \left\{ (i_k, j_k) \mid j_k \neq j_{k \pm 1} \text{ and } i_k \neq i_{k \pm 1} \right\} \tag{16}$$

These anchor points will serve as the control nodes for piecewise cubic Hermite interpolating polynomial (PCHIP) interpolation in seismic-well tying, enabling the construction of a smooth and monotonic depth mapping path.

# 3. Synthetic signal tests

To systematically verify the matching accuracy, noise-handling capability, and the response mechanism of the depth constraint of the proposed sub-DCsoft-DTW method, a synthetic data test is designed as follows. As illustrated in Fig. 4, the synthetic seismic record is generated from the actual well-log curves (P-wave velocity Fig. 4a and density Fig. 4b) utilizing the reference depth-domain wavelet shown in Fig. 1b. The depth-variant wavelets formed at each depth are depicted in Fig. 4c. By applying Eq. 6, the corresponding depth-variant wavelet matrix is constructed and convolved with the reflection coefficients to synthesize the noise-free depth-domain trace (Fig. 4d). This noise-free trace is used as the reference signal for matching. To systematically evaluate the noise-handling capability of the proposed method, full-band Gaussian white noise (covering all frequencies) is added to this noise-free trace to obtain a noisy record with a signal-to-noise ratio (SNR) of 5 dB (Fig. 4e), and the added pure noise is shown in Fig. 4f.

To simulate the local stretching and compression of the synthetic trace caused by velocity modeling errors in practical seismic-well tying, the 3.1–3.3 km depth interval is extracted as the well-side synthetic trace, and a depth-dependent depth-shift field is applied to it. The depth shift is formulated as:

$$\boldsymbol{\eta}(h) = 20 \times \left[ 1 - \cos\left( \frac{2\pi (h - 3100)}{150} \right) \right] - 50 \tag{17}$$

After stretching, the sequence is resampled to a uniform 1 m interval, yielding the final distorted signal for matching (red curve in Fig. 5a). The resulting short sequence (well-side synthetic trace) contains 230 samples, while the long sequence (seismic trace) contains 601 samples. To comprehensively evaluate the performance of the proposed method, the comparative experiments are divided into two groups.

First, to verify the effectiveness of the soft-minimum operator and the depth constraint, four internal ablation methods are constructed by setting the smoothing parameter $\gamma$ and the depth weight $\lambda$ to zero or non-zero values: sub-DC-DTW (no-depth), sub-DC-DTW (with-depth), sub-DCsoft-DTW (no-depth), and sub-DCsoft-DTW (with-depth). Among them, sub-DCsoft-DTW (with-depth) is the complete method proposed in this paper, while the other three serve as internal comparison methods. All these four methods employ the same DC band and subsequence matching, differing only in whether the values of $\gamma$ and $\lambda$ are zero or non-zero.

Second, to validate the necessity of the subsequence matching strategy, the proposed method is compared with two external global alignment baselines: the Standard DTW and the Sakoe-Chiba constrained DTW (SC-DTW, Niu et al., 2024).

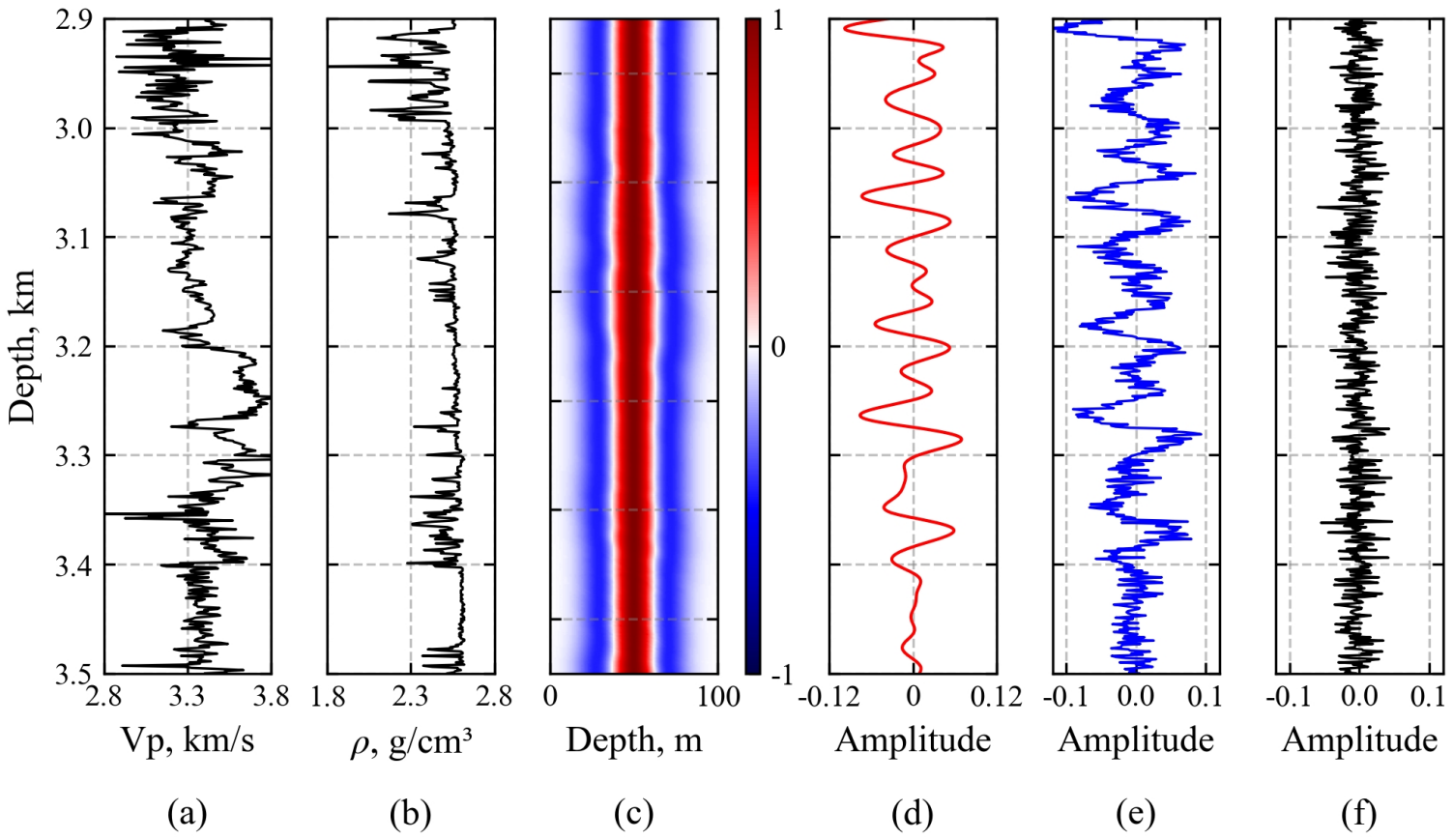

Fig. 4. Schematic diagram of DVWS depth-domain synthetic trace generation. (a) P-wave velocity. (b) density. (c) depth-variant wavelets. (d) Noise-free synthetic depth-domain trace. (e) Noisy trace with SNR = 5 dB. (f) Added Gaussian noise.

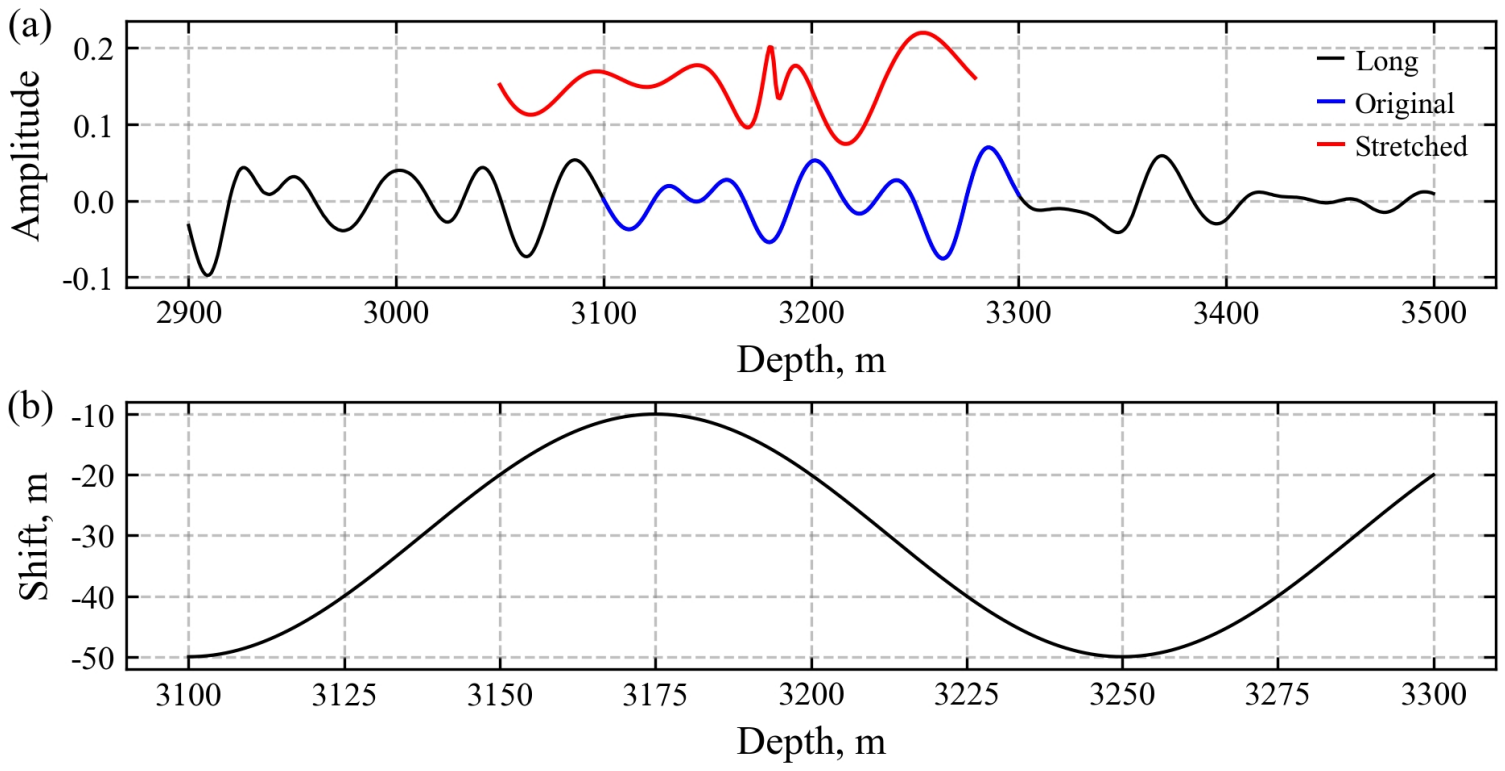

Fig. 5. Synthetic data test model. (a) Waveforms of the long sequence (black), the original segment (blue), and the stretched signal (red). (b) Theoretical depth shift curve.

### *3.1. Algorithmic validity and ablation analysis*

We first evaluate the two external global alignment methods under the 5 dB noise condition. Standard DTW and SC-DTW (Niu et al., 2024) require the two sequences to be strictly of equal length. To meet this requirement for matching a short sequence (230 samples) and a long sequence (601 samples), an equal-length segment must be artificially truncated from the long sequence and resampled (Fig. 6 (b), Fig. 7 (b)). Furthermore, because the theoretical maximum stretch designed in this study is 50 m, a Sakoe-Chiba (SC) band of 50 m is set to accommodate this maximum allowable stretch.

As shown in Fig. 6 (a) and Fig. 7 (a), both methods calculate the accumulated cost matrix and search for a single path strictly from the top-left to the bottom-right (red curves; the blank zones in Fig. 7 (a) lie outside the SC band). Enforcing strict endpoint alignment inevitably causes severe deviations at the sequence ends when waveforms are corrupted by intense noise. Although we apply anchor-point interpolation to discard these erroneous endpoints, this post-processing cannot correct the overall matching path. As a result, both methods fail to recover the correct depth shift near 3300 m depth (Fig. 8 (a) and Fig. 8 (c)). This demonstrates that classical global alignment methods cannot guarantee accurate depth correspondence across the entire sequence under noisy conditions, highlighting the essential need for a subsequence matching strategy that does not require forced endpoint alignment.

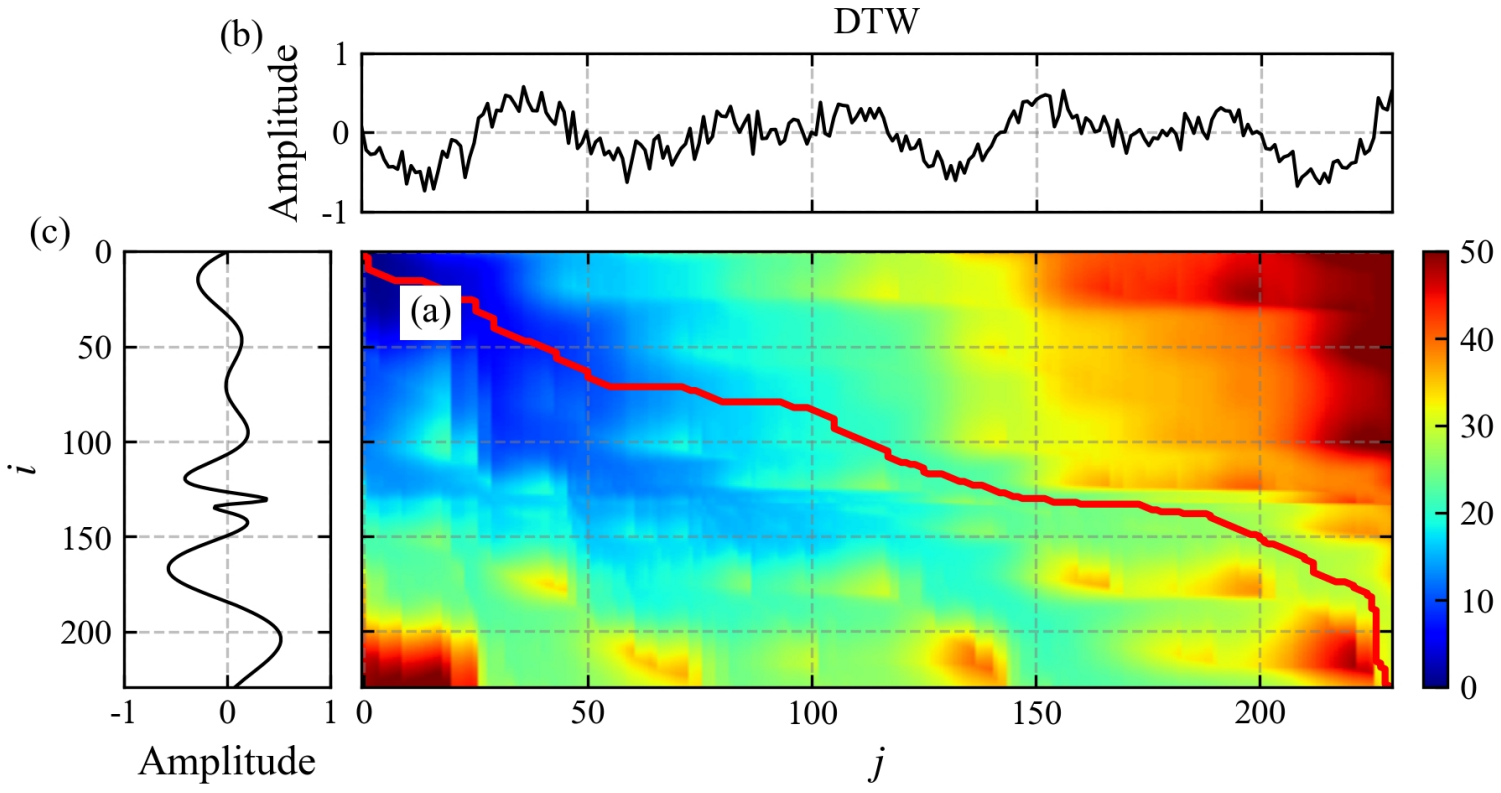

Fig. 6 DTW: (a) accumulated cost matrix with the optimal warping path (red). (b) equal-length segment of the long sequence. and (c) short sequence.

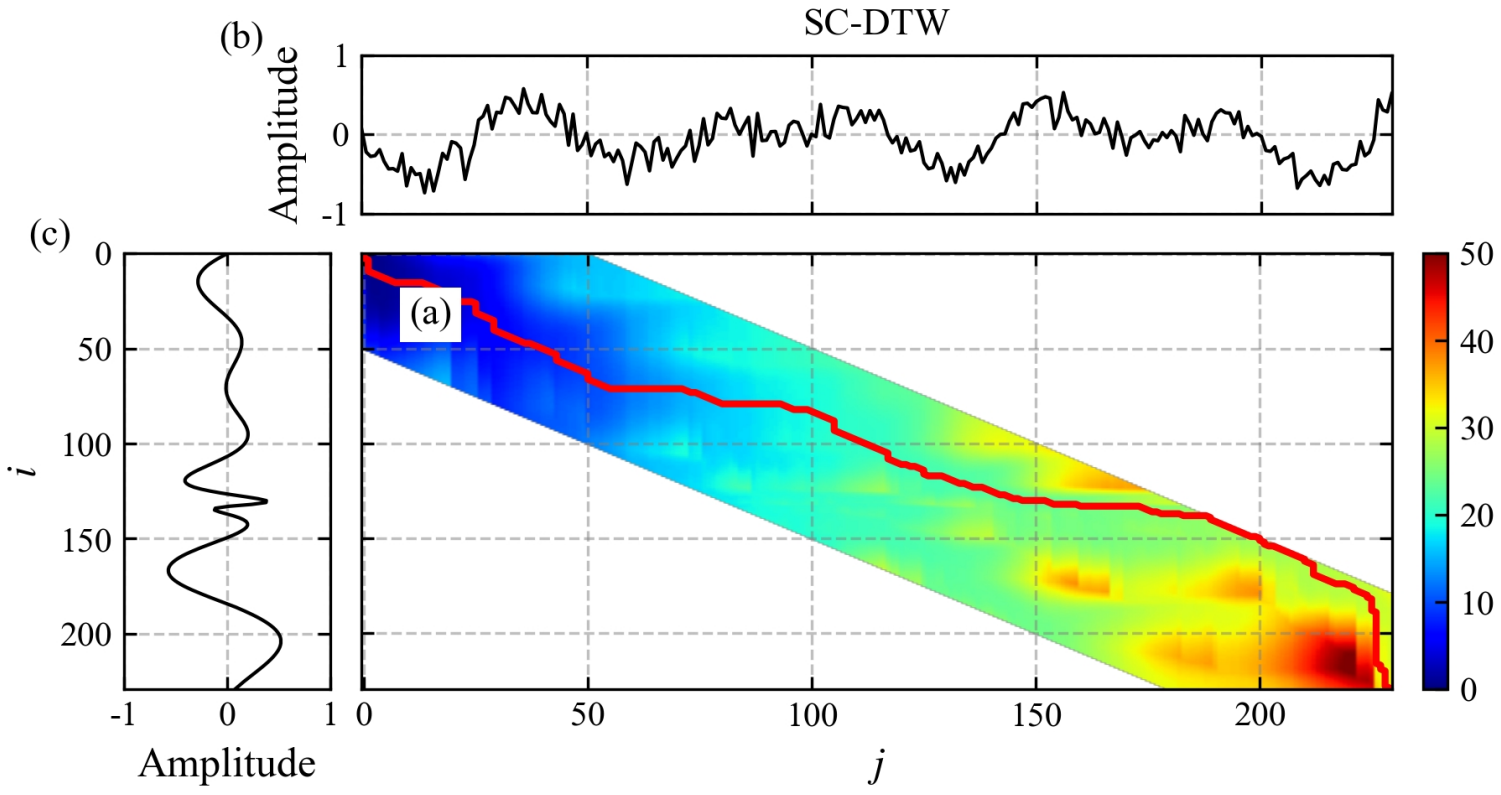

Fig. 7 SC-DTW: (a) accumulated cost matrix with the optimal warping path (red; blank zones lie outside the Sakoe–Chiba band). (b) equal-length segment of the long sequence. and (c) short sequence.

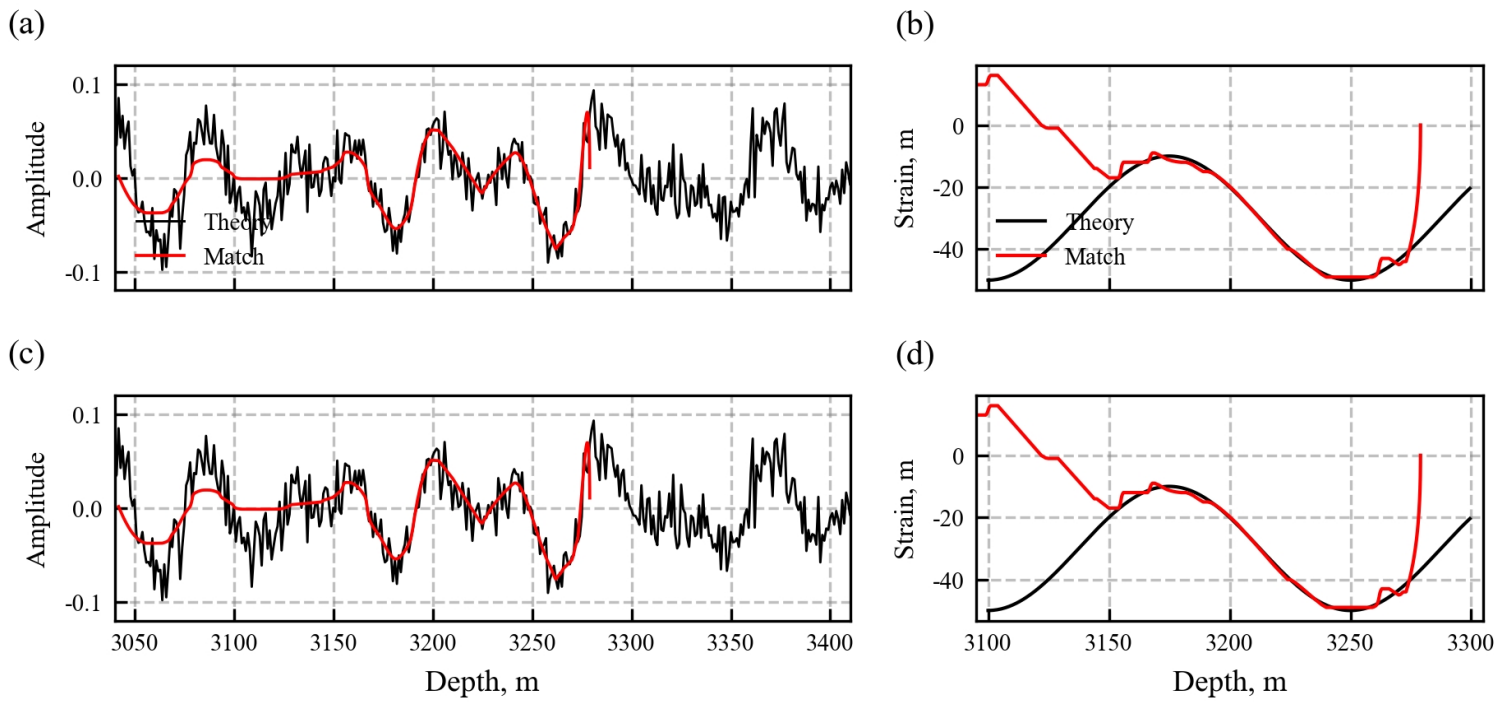

Fig. 8 Optimal matching results of DTW and SC-DTW under noisy conditions (SNR = 5 dB). (a), (b) DTW, and (c), (d) SC-DTW. Left/right panels show waveform/depth-shift comparisons. Black/red curves denote theoretical/matched values.

To overcome this limitation, we apply the four subsequence-based variants (sub-DC-DTW and sub-DCsoft-DTW) to automatically localize the optimal matching subsegment. Before matching, only the amplitude values are standardized to remove dimensional discrepancies, while the depth axis is retained in physical units. In the depth-constraint term, the depth scale $\sigma$ is set to 150 m to control the penalty on depth deviations; this acts as a soft, quadratic penalty rather than a hard cutoff. First, the accumulated cost (AC) curves are calculated (Fig. 9), with the specific $\gamma$ and $\lambda$ annotations for each method. Due to the subsequence matching strategy, multiple local minima emerge on these curves, serving as candidate matching endpoints. For DTW-type methods, paths are backtracked using the minimum rule. For soft-DTW-type methods, the soft alignment matrix is computed first, from which the paths are backtracked. The matching paths (red curves) are superimposed on the respective accumulated cost matrices (Fig. 10).

Subsequence matching generates multiple candidate paths. To select the optimal result objectively, we evaluate each candidate using the accumulated cost (AC), the stretch ratio (SR, Eq. 18), and the average and maximum anchor depth mismatch ($\mathrm{ADM}_{\mathrm{ave}}$, Eq. 19; $\mathrm{ADM}_{\mathrm{max}}$, Eq. 20), which characterize the waveform similarity, the overall stretching, and the overall and worst-case depth deviations at the anchor points, respectively.

SR is calculated based on the index sequence of the matching path:

$$\mathrm{SR} = \frac{j_K - j_1}{i_K - i_1} \tag{18}$$

The $\mathrm{ADM}_{\mathrm{ave}}$ and $\mathrm{ADM}_{\mathrm{max}}$ are calculated based on the depth values matched by anchor

points:

$$\mathrm{ADM}_{\mathrm{ave}} = \frac{1}{K}\sum_{k=1}^{K}\left|\mathbf{h}_1\left(\mathbf{P}*(k,1)\right)-\mathbf{h}_2\left(\mathbf{P}*(k,2)\right)\right| \tag{19}$$

$$\mathrm{ADM}_{\max} = \max_{1\le k\le K}\left|\mathbf{h}_1\left(\mathbf{P}*(k,1)\right)-\mathbf{h}_2\left(\mathbf{P}*(k,2)\right)\right| \tag{20}$$

The candidate paths are evaluated with the above metrics and the results are summarized in Table 1. The optimal path is chosen by four rules: (i) discard candidates with $\mathrm{ADM}_{\max}$ > 150 m (if all are discarded, keep all); (ii) accept the smallest-AC candidate if it also has the SR closest to 1 and the smallest $\mathrm{ADM}_{\max}$; (iii) otherwise, accept the smallest-$\mathrm{ADM}_{\max}$ candidate if all others exceed twice its $\mathrm{ADM}_{\max}$ or exceed it by more than 20 m; (iv) otherwise, take the candidate with the SR closest to 1. This rule favors waveform-consistent paths while explicitly rejecting paths that drift to an incorrect depth, and it degrades gracefully when no candidate is clearly dominant. Applying this rule, the four methods select the paths shown in Fig. 10, with endpoints EndIdx = 312, 384, 400 and 400, respectively. In the figure, all candidate paths are drawn as thin red lines, the selected path is highlighted with a thicker red line, and its endpoint is marked with a red star.

The depth shifts and matched waveforms obtained from the selected paths are shown in Fig. 11. As shown in Fig. 11a, the DTW variant (sub-DC-DTW (no-depth)) fails to achieve a successful match without the depth constraint. Although the subsequence matching algorithm allows free searching for both endpoints, this method still fails to obtain a good match under 5 dB noise interference. After introducing the depth constraint (sub-DC-DTW (with-depth)), the matching performance is significantly improved; however, it remains affected by noise, resulting in obvious matching errors at the left endpoint. Both hard-DTW variants exhibit severe step-like jumps in their recovered depth shift curves (Fig. 11b and d).

In sharp contrast, both soft-DTW variants maintain high matching accuracy, which benefits from the noise-resistant mechanism of the soft-minimum operator: when calculating the accumulated cost, it performs an exponential weighted fusion of the three local predecessor paths (up, left, diagonal) at the current grid point, instead of forcing the selection of a single minimum. This effectively suppresses false local minima induced by noise; conversely, the hard-minimum operator is prone to locking onto erroneous paths once the waveform is contaminated. A further comparison between the two soft-DTW variants reveals that sub-DCsoft-DTW (no-depth) without the depth constraint still exhibits local depth deviations; after adding the depth constraint (sub-DCsoft-DTW (with-depth)), depth shifts are effectively suppressed, the matching path becomes smoother and more reasonable, and the accuracy is significantly improved. This comparison demonstrates that the soft-minimum operator and the depth constraint possess a clear complementarity: the former enhances noise resistance, while the latter constrains the alignment path and suppresses depth shifts.

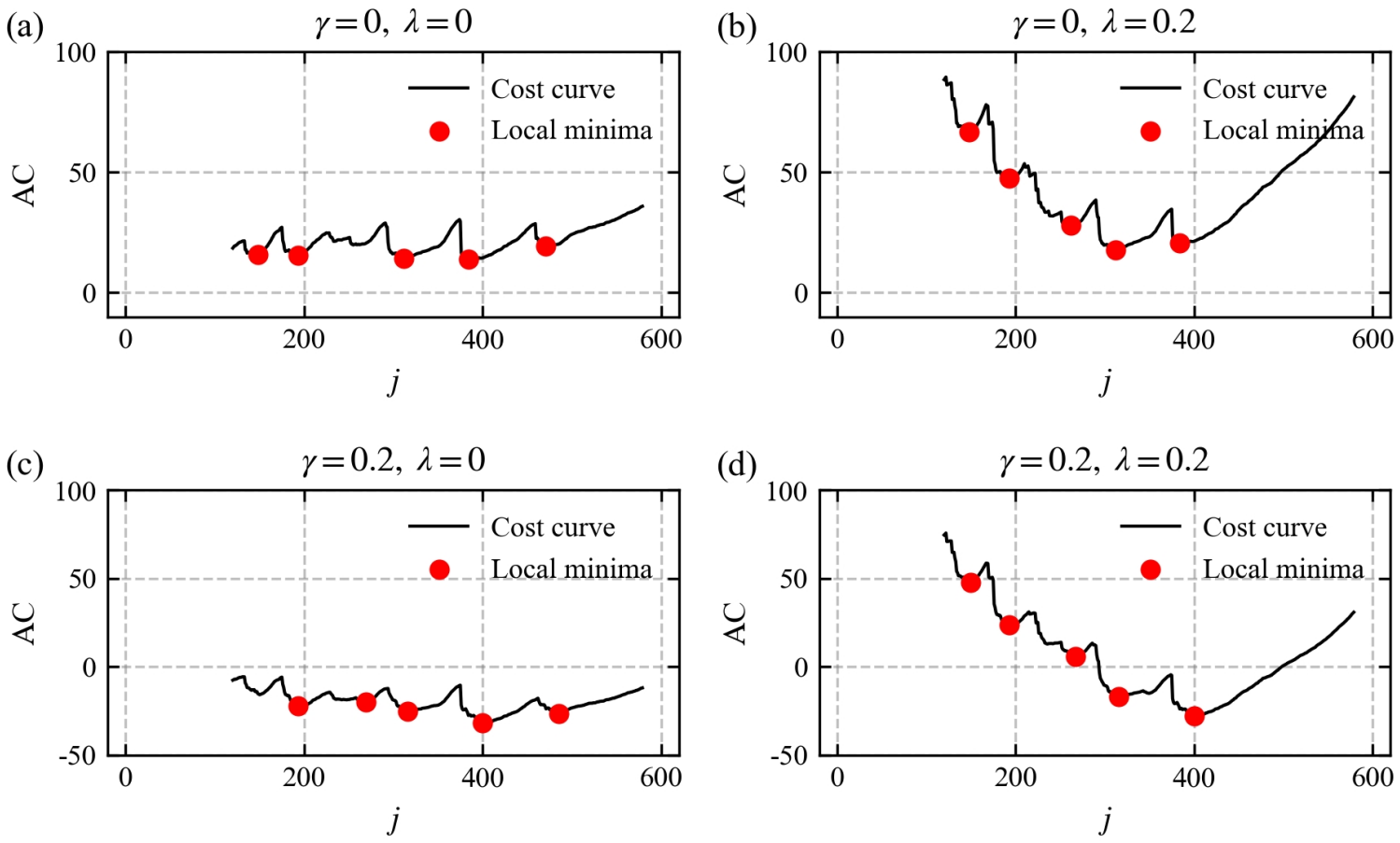

Fig. 9. Subsequence accumulated cost curves for the four methods. (a) sub-DC-DTW (no-depth), (b) sub-DC-DTW (with-depth), (c) sub-DCsoft-DTW (no-depth), and (d) sub-DCsoft-DTW (with-depth). Red dots denote local minima (candidate endpoints)

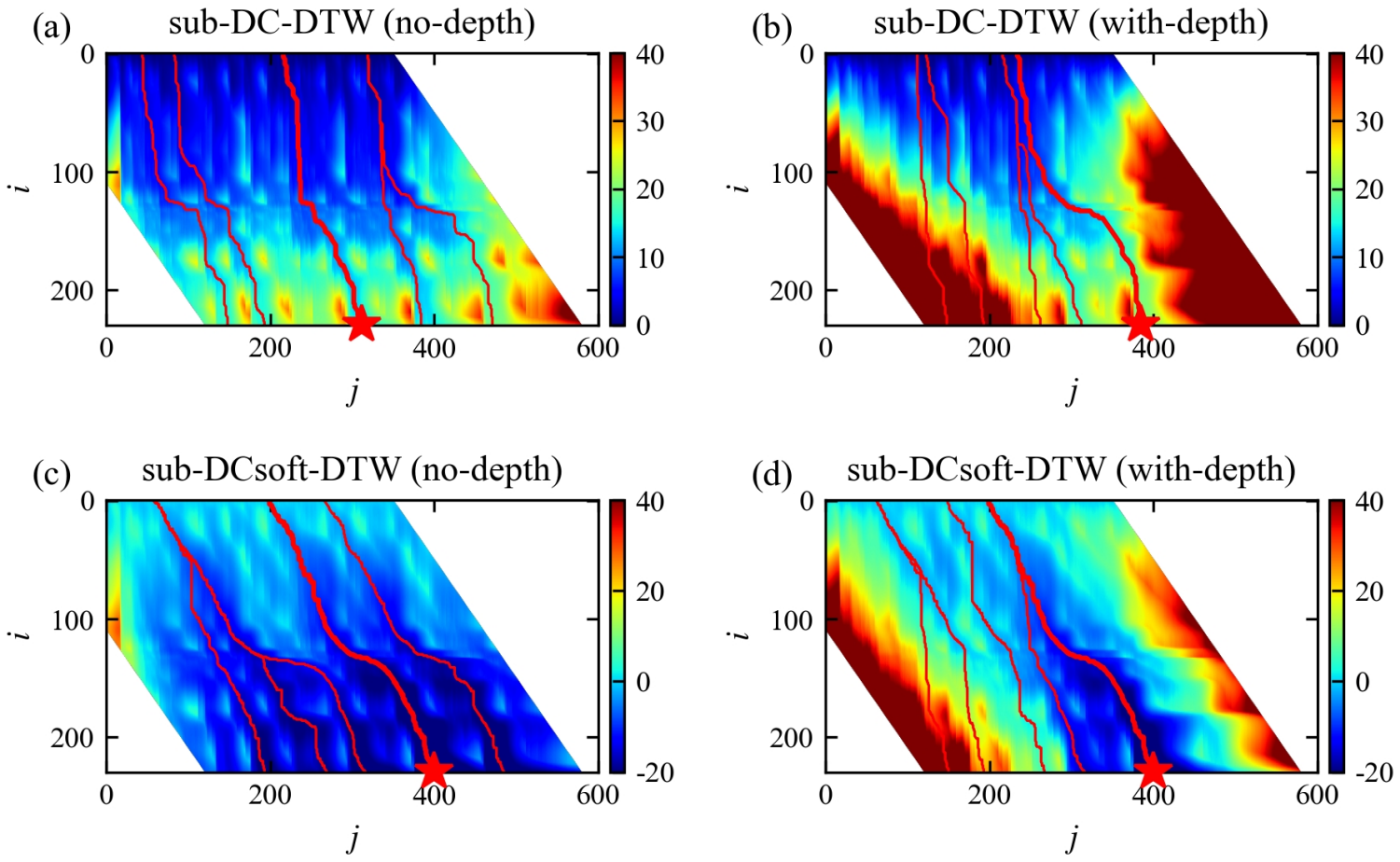

Fig. 10. Accumulated cost matrices and matching paths for the four methods. (a) sub-DC-DTW (no-depth), (b) sub-DC-DTW (with-depth), (c) sub-DCsoft-DTW (no-depth), and (d) sub-DCsoft-DTW (with-depth). Red curves denote the backtracked matching paths.

TABLE 1

Candidate path metrics under noisy conditions (SNR = 5 dB) for the four methods

| Method | Path | EndIdx | AC | SR | $ADM_{ave}$ | $ADM_{max}$ |
|---|---|---|---|---|---|---|
| sub-DC-DTW (no-depth) | 1 | 384.00 | 13.78 | 0.29 | 82.97 | 146.00 |
| | 2 | 312.00 | 14.31 | 0.42 | 43.75 | 64.00 |
| | 3 | 193.00 | 15.62 | 0.48 | 145.03 | 181.00 |
| | 4 | 148.00 | 15.77 | 0.46 | 184.89 | 225.00 |
| | 5 | 471.00 | 19.19 | 0.67 | 118.20 | 146.00 |
| sub-DC-DTW (with-depth) | 1 | 312.00 | 17.68 | 0.42 | 40.83 | 64.00 |
| | 2 | 384.00 | 20.52 | 0.66 | 36.12 | 82.00 |
| | 3 | 262.00 | 27.84 | 0.20 | 67.18 | 112.00 |
| | 4 | 193.00 | 47.41 | 0.31 | 103.31 | 159.00 |
| | 5 | 148.00 | 66.76 | 0.16 | 190.33 | 224.00 |
| sub-DCsoft-DTW (no-depth) | 1 | 400.00 | -31.58 | 0.88 | 34.12 | 49.00 |
| | 2 | 485.00 | -26.51 | 0.96 | 112.57 | 135.00 |
| | 3 | 316.00 | -25.12 | 1.13 | 66.24 | 110.00 |
| | 4 | 193.00 | -22.07 | 0.59 | 141.33 | 162.00 |
| | 5 | 269.00 | -20.17 | 0.92 | 101.48 | 110.00 |
| sub-DCsoft-DTW (with-depth) | 1 | 400.00 | -27.74 | 0.88 | 35.60 | 49.00 |
| | 2 | 316.00 | -16.86 | 0.51 | 41.96 | 64.00 |
| | 3 | 267.00 | 5.89 | 0.52 | 39.68 | 90.00 |
| | 4 | 193.00 | 23.54 | 0.57 | 105.28 | 167.00 |
| | 5 | 150.00 | 47.69 | 0.38 | 154.62 | 227.00 |

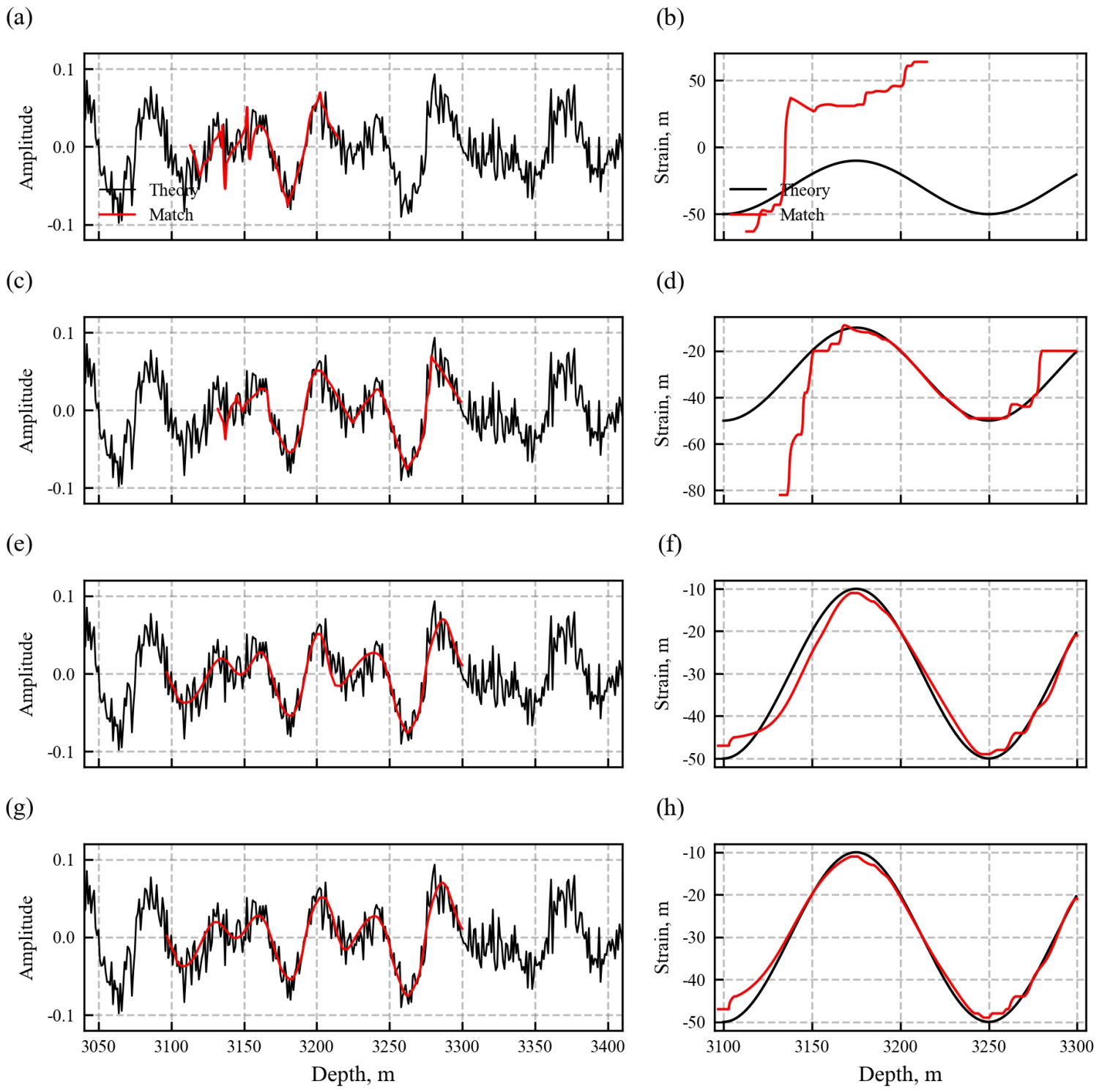

Fig. 11. Optimal matching results of the four subsequence methods under noisy conditions (SNR = 5 dB). (a), (b) sub-DC-DTW (no-depth), (c), (d) sub-DC-DTW (with-depth), (e), (f) sub-DCsoft-DTW

(no-depth), and (g), (h) sub-DCsoft-DTW (with-depth). Left/right panels show waveform/depth-shift comparisons. Black/red curves denote theoretical/matched values.

Table 2 quantifies the recovery accuracy of the six methods in terms of the mean and maximum depth recovery errors ($\mathrm{DRE}_{\mathrm{ave}}$ and $\mathrm{DRE}_{\mathrm{max}}$, in meters), which measure the overall and worst-case deviations between the recovered and true depth shifts; smaller values indicate better matching. The two global methods, DTW and SC-DTW, yield identical errors (18.075 m and 58.000 m), confirming that the Sakoe–Chiba constraint alone cannot remedy the endpoint-alignment problem. Among the subsequence variants, the hard-DTW method without the depth constraint is the least accurate (44.569 m and 87.590 m), whereas enabling the depth constraint reduces these errors to 6.931 m and 32.247 m. Both soft-DTW variants are markedly more accurate: 1.822 m and 8.921 m without the depth constraint, and 1.163 m and 4.458 m with it. The best result, obtained by sub-DCsoft-DTW (with-depth), lowers the mean error by about 83% relative to its hard-DTW counterpart (1.163 vs. 6.931 m) and by about 94% relative to the global DTW, confirming that the soft-minimum operator drives the accuracy gain while the depth constraint provides a further consistent reduction in both mean and maximum errors.

TABLE 2

Recovery accuracy of the six methods (SNR = 5 dB): mean and maximum depth recovery error ($\mathrm{DRE}_{\mathrm{ave}}$, and $\mathrm{DRE}_{\mathrm{max}}$

| Method | DTW | SC-DTW | sub-DC-DTW (no-depth) | sub-DC-DTW (with-depth) | sub-DCsoft-DTW (no-depth) | sub-DCsoft-DTW (with-depth) |
| --- | --- | --- | --- | --- | --- | --- |
| $\mathrm{DRE}_{\mathrm{ave}}$ (m) | 18.075 | 18.075 | 44.569 | 6.931 | 1.822 | 1.163 |
| $\mathrm{DRE}_{\mathrm{max}}$ (m) | 58.000 | 58.000 | 87.590 | 32.247 | 8.921 | 4.458 |

## *3.2. Hyperparameter sensitivity analysis*

The proposed sub-DCsoft-DTW (with-depth) involves three hyperparameters: the smoothing parameter $\gamma$, the depth weight $\lambda$, and the depth scale $\sigma$. To isolate their individual effects, a one-at-a-time (OAT) design is adopted: while one parameter is varied, the other two are fixed at their base values ($\gamma = 0.2$, $\lambda = 0.3$, $\sigma = 150$ m). Four noise levels (SNR = 20, 10, 5 and 1 dB) are considered, each averaged over ten independent noise realizations, and the mean depth recovery error ($\mathrm{DRE}_{\mathrm{ave}}$) is used as the sensitivity metric. The remaining settings are identical to those in Section 3.1 and are summarized in Table 3. The detailed sensitivity results are presented in Tables 4–6, which report $\mathrm{DRE}_{\mathrm{ave}}$ as a function of $\gamma$, $\lambda$ and $\sigma$, respectively, at the four noise levels. Since $\lambda$ and $\sigma$ affect the depth-constraint term only through $\beta = \lambda/\sigma^2$, the sensitivity results below should be understood as conditional on the fixed value of the other parameter.

Fig. 12 (a) shows $\mathrm{DRE}_{\mathrm{ave}}$ versus $\gamma$, whose sensitivity increases with noise. At 20 dB the curve is relatively flat over $\gamma$ = 0.1–0.4 (0.43–0.52 m). As noise increases, the curve narrows and develops a pronounced minimum: $\gamma = 0$ reaches 5.70 m at 10 dB and 43.61 m at 5 dB, whereas the minimum remains at 0.95–1.63 m. This behavior can be attributed to two competing effects: a too-small $\gamma$ provides insufficient smoothing, so noise-induced spurious minima survive and the path can lock onto a wrong extremum, whereas a too-large $\gamma$ over-smooths the cost surface, blurring the true minimum and biasing the path. Both cases raise the error. The optimal $\gamma$ therefore contracts to a narrow 0.15–0.2 window once noise is significant, and $\gamma = 0.2$ is used as the default.

Fig. 12 (b) shows the effect of $\lambda$. At 20 and 10 dB the curve is flat (0.43–0.53 m and 1.00–1.19 m), and the lowest errors occur at small $\lambda$ (0.1–0.2), indicating that when the waveform is reliable the depth weight should be kept low so that the waveform term dominates. At 1 dB the response becomes non-monotonic with a clear interior optimum: $\lambda = 0$ gives 7.18 m and $\lambda \geq 0.3$ gives 7.87–30.14 m, whereas $\lambda = 0.2$ gives 2.35 m. Thus, both a too-small and a too-large depth weight are detrimental at low SNR: the former leaves the path insufficiently constrained, while the latter over-constrains the alignment and lets the depth term override waveform similarity. A moderate $\lambda$ (≈0.2–0.3) is therefore recommended.

Fig. 12 (c) shows the influence of $\sigma$. Since the depth penalty scales as $1/\sigma^2$, a larger $\sigma$ corresponds to a weaker depth constraint. At 20 dB the error decreases slightly as $\sigma$ increases, consistent with letting the reliable waveform dominate. At 1 dB a clear interior optimum appears: a too-small $\sigma$ (≤100 m) over-constrains the path, whereas a too-large $\sigma$ (≥400 m) weakens the constraint too much, and both raise the error markedly, while the minimum occurs near $\sigma = 200$ m. The response is therefore L-shaped at high SNR but U-shaped at low SNR. For the present theoretical model, whose maximum depth stretch is 50 m, σ is recommended to be 2–5 times this stretch; within this range the error remains low, and 200 m is preferable at 1 dB.

When the waveform is reliable, the depth-constraint weight should be reduced so that the waveform term dominates. $\gamma$ is the most sensitive parameter, but its sensitivity manifests mainly as a penalty for extreme values rather than a requirement for fine tuning; $\gamma = 0.2$ therefore serves as an adequate default across the tested noise levels. $\lambda$ acts as a moderate constraint (≈0.2–0.3), and $\sigma$ defines a broad low-error plateau (about 2–5 times the maximum stretch, i.e., 100–250 m) rather than a unique optimum. These findings provide the basis for the default settings used in the subsequent experiments.

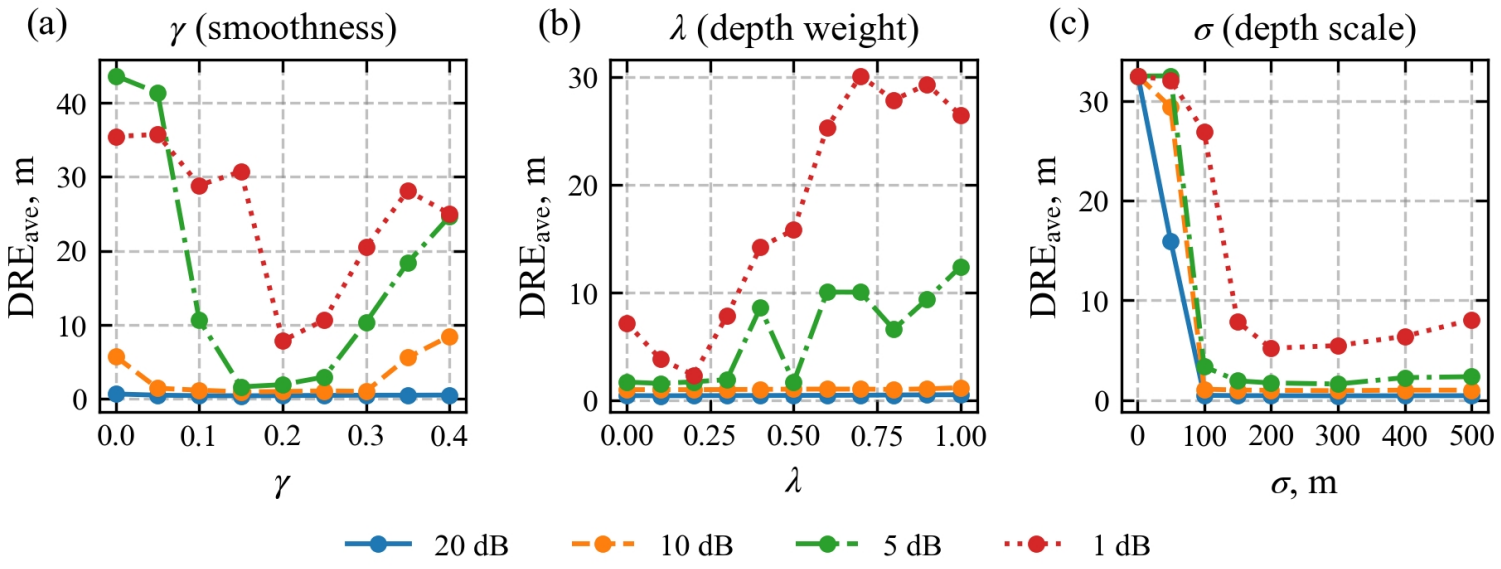

Fig. 12 Single-parameter sensitivity of $DRE_{ave}$ for sub-DCsoft-DTW (with-depth): (a) $\gamma$, (b) $\lambda$, (c) $\sigma$. Each curve corresponds to one SNR (20, 10, 5 and 1 dB); the other two parameters are fixed at their base values. Values are 10-seed means.

TABLE 3

Hyperparameters used in the synthetic experiments

| Item | Depth weight | Depth scale | Smoothing parameter | Left DC-band width | Right DC-band width |
| --- | --- | --- | --- | --- | --- |
| Symbol | $\lambda$ | $\sigma$ | $\gamma$ | $dl$ | $dr$ |
| Value | 0.3 | 150 m | 0.2 | 120 | 250 |

TABLE 4

$DRE_{ave}$ (m) as a function of the smoothing parameter $\gamma$ at SNR = 20, 10, 5 and 1 dB

| SNR | 0.00 | 0.05 | 0.10 | 0.15 | 0.20 | 0.25 | 0.30 | 0.35 | 0.40 |
| --- | --- | --- | --- | --- | --- | --- | --- | --- | --- |
| 20 dB | 0.671 | 0.504 | 0.440 | 0.425 | 0.447 | 0.477 | 0.499 | 0.501 | 0.521 |
| 10 dB | 5.702 | 1.442 | 1.185 | 0.954 | 1.011 | 1.083 | 1.026 | 5.593 | 8.461 |
| 5 dB | 43.607 | 41.333 | 10.656 | 1.630 | 1.933 | 2.967 | 10.336 | 18.385 | 24.601 |
| 1 dB | 35.429 | 35.704 | 28.833 | 30.704 | 7.865 | 10.648 | 20.508 | 28.100 | 25.003 |

TABLE 5

$\mathrm{DRE}_{\mathrm{ave}}$ (m) as a function of the depth weight $\lambda$ at SNR = 20, 10, 5 and 1 dB

| SNR | 0.0 | 0.1 | 0.2 | 0.3 | 0.4 | 0.5 | 0.6 | 0.7 | 0.8 | 0.9 | 1.0 |
|---|---|---|---|---|---|---|---|---|---|---|---|
| 20 dB | 0.449 | 0.431 | 0.443 | 0.447 | 0.453 | 0.462 | 0.472 | 0.481 | 0.504 | 0.518 | 0.526 |
| 10 dB | 1.000 | 1.007 | 0.998 | 1.011 | 1.026 | 1.048 | 1.052 | 1.054 | 1.017 | 1.073 | 1.186 |
| 5 dB | 1.700 | 1.579 | 1.727 | 1.933 | 8.616 | 1.695 | 10.062 | 10.057 | 6.602 | 9.406 | 12.411 |
| 1 dB | 7.181 | 3.847 | 2.354 | 7.865 | 14.223 | 15.849 | 25.337 | 30.137 | 27.884 | 29.364 | 26.487 |

TABLE 6

$\mathrm{DRE}_{\mathrm{ave}}$ (m) as a function of the depth scale $\sigma$ at SNR = 20, 10, 5 and 1 dB

| SNR | 1 | 50 | 100 | 150 | 200 | 300 | 400 | 500 |
|---|---|---|---|---|---|---|---|---|
| 20 dB | 32.515 | 15.962 | 0.477 | 0.447 | 0.442 | 0.433 | 0.434 | 0.445 |
| 10 dB | 32.515 | 29.393 | 1.098 | 1.011 | 0.981 | 0.943 | 0.999 | 1.000 |
| 5 dB | 32.515 | 32.535 | 3.370 | 1.933 | 1.725 | 1.616 | 2.256 | 2.350 |
| 1 dB | 32.515 | 32.098 | 26.936 | 7.865 | 5.208 | 5.470 | 6.407 | 8.055 |

### *3.3. Noise sensitivity analysis*

The noise experiments use $\gamma = 0.2$ and $\lambda = 0.2$ for the depth-constrained variant, while the no-depth variant retains $\lambda = 0$; the remaining parameters are identical to those in Section 3.2. For each SNR (20, 10, 5 and 1 dB), 100 independent realizations of Gaussian white noise are added to the long sequence. All methods share the same noisy traces, so that differences arise solely from the matching strategy. Depth recovery accuracy is quantified by $\mathrm{DRE}_{\mathrm{ave}}$, and the proportion of realizations satisfying $\mathrm{DRE}_{\mathrm{ave}} \leqslant 5$ m is reported as the success rate. Figure 13 and Table 7 show that the two soft-DTW variants remain in the low-error regime at all noise levels: their medians are 0.44–0.46 m at 20 dB, 0.86–0.93 m at 10 dB, 1.41–1.49 m at 5 dB and 2.46–2.69 m at 1 dB, and their success rates are 100% at 20 and 10 dB, 99% at 5 dB and 73–83% at 1 dB. In contrast, the hard-DTW variants deteriorate rapidly, with the with-depth variant reaching 7.1 m at 5 dB and 43.2 m at 1 dB; the global DTW/SC-DTW remains at approximately 17–18 m throughout, reflecting a systematic offset that is independent of noise; their 0% success rate arises because this offset, caused by incorrect matching at both sequence ends, exceeds the 5 m criterion. Figure 14 provides a qualitative explanation: the hard variants exhibit step-like jumps and extended flat segments, indicating that the path is locked to an incorrect local minimum, whereas the soft variants follow the theoretical strain more closely, with residual local deviations at 1 dB. The 1D and 2D variants are comparable at 20–5 dB; at 1 dB, the depth constraint raises the success rate from 73% to 83% and reduces the median error from 2.686 to 2.462 m. Overall, the soft-minimum operator provides the main noise robustness, while the depth constraint plays a stabilizing role under strong noise.

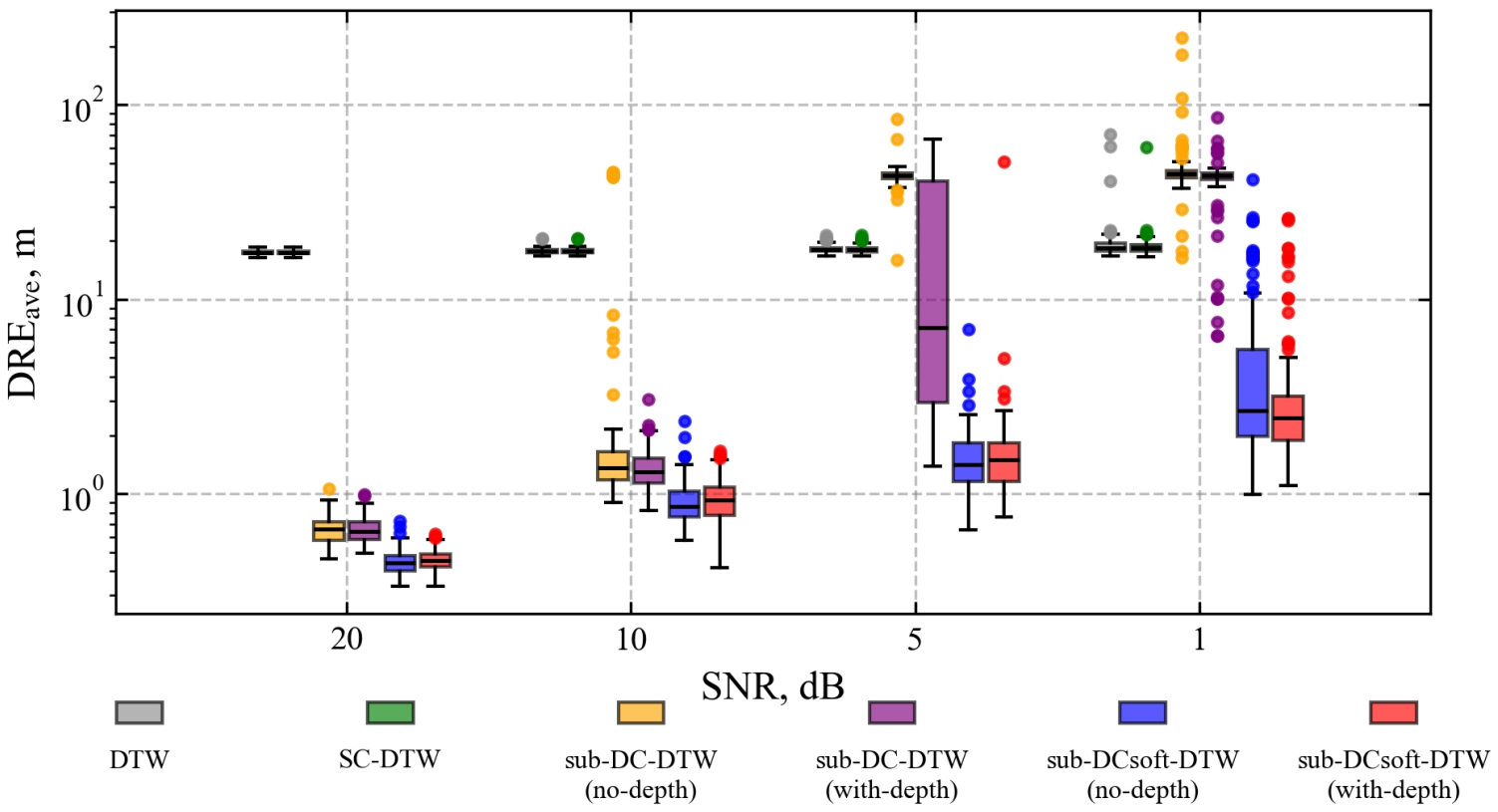

Fig. 13. Distributions of $\mathrm{DRE}_{ave}$ for the six methods at SNR = 20, 10, 5 and 1 dB (100 realizations each). The central line denotes the median, the box the 25–75% interval, and the dots denote outliers.

TABLE 7

Success rate (%) with $\mathrm{DRE}_{ave}$ (m) $\leq$ 5 m over 100 realizations

| SNR | DTW | SC-DTW | sub-DC-DTW (no-depth) | sub-DC-DTW (with-depth) | sub-DCsoft-DTW (no-depth) | sub-DCsoft-DTW (with-depth) |
| --- | --- | --- | --- | --- | --- | --- |
| 20 dB | 0 | 0 | 100 | 100 | 100 | 100 |
| 10 dB | 0 | 0 | 90 | 100 | 100 | 100 |
| 5 dB | 0 | 0 | 0 | 37 | 99 | 99 |
| 1 dB | 0 | 0 | 0 | 0 | 73 | 83 |

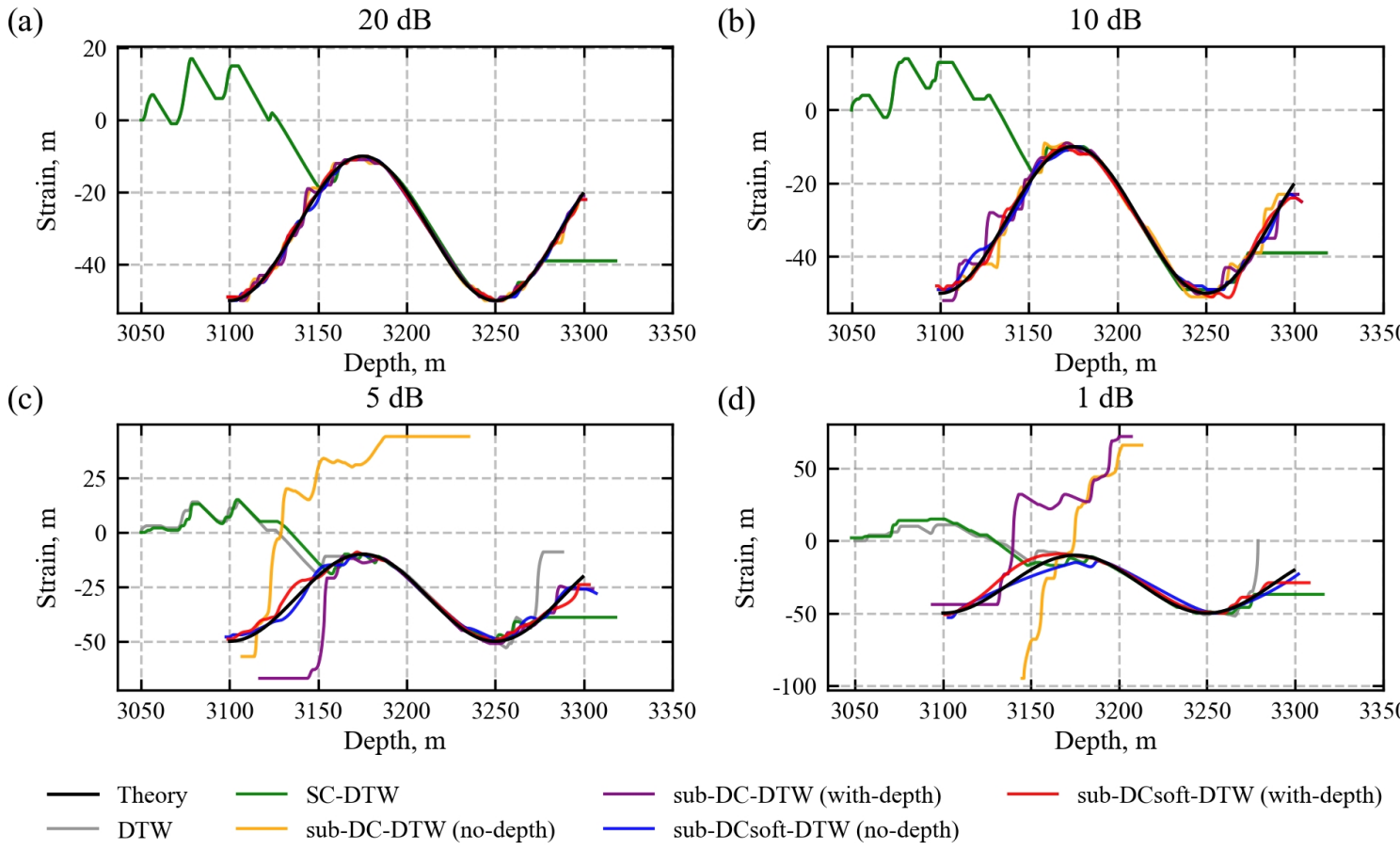

Fig. 14 Recovered strain (colored) versus theoretical strain (black) at each noise level. Each curve is from the realization whose $\mathrm{DRE}_{ave}$ is closest to the method's median

# 4. Field data applications

For the application testing, depth-domain field data from Work Area A are selected. The depth range is 2.8 km to 3.6 km with a sampling interval of 5 m. There are six available wells (Well A-F) in the area, all of which possess complete P-wave velocity and density logs. The tying procedure is first illustrated on Well B, where the two methods are compared under identical initial conditions, and a nearly uniform parameter set is then applied to the remaining five wells, with only $\sigma$ at Well A and $\gamma$ at Well D adjusted. The well-log data for Well B are shown in Fig. 15. The P-wave velocity (Fig. 15a) and density (Fig. 15b) logs are resampled to 1 m over 3.00–3.23 km, and the corresponding reflection coefficients are shown in Fig. 15c. The adjacent seismic trace (black curve in Fig. 15d) is resampled from 5 m to 1 m over the same interval. The amplitude spectrum of this trace is used to estimate an initial zero-phase statistical wavelet (Fig. 16a), from which the synthetic trace is generated (red curve in Fig. 15d). The amplitude spectra of the synthetic and observed traces (Fig. 16b) are consistent over the dominant frequency band, verifying the match between the synthetic trace and the seismic data in the wavenumber domain.

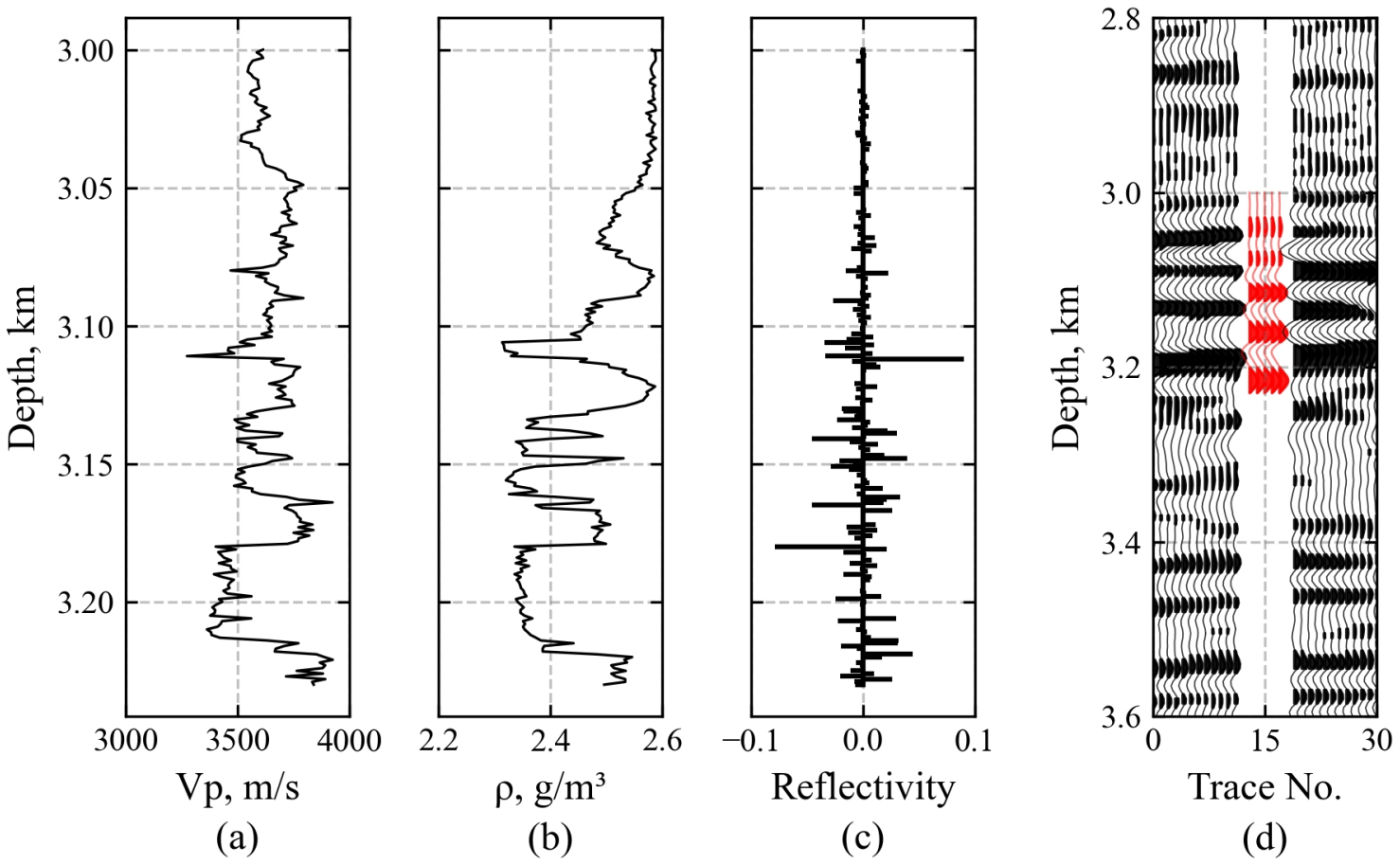

Fig. 15. Well-log data and seismic traces for Well B. (a) P-wave velocity; (b) density; (c) reflectivity; (d) seismic traces (black curve) and synthetic traces (red curve).

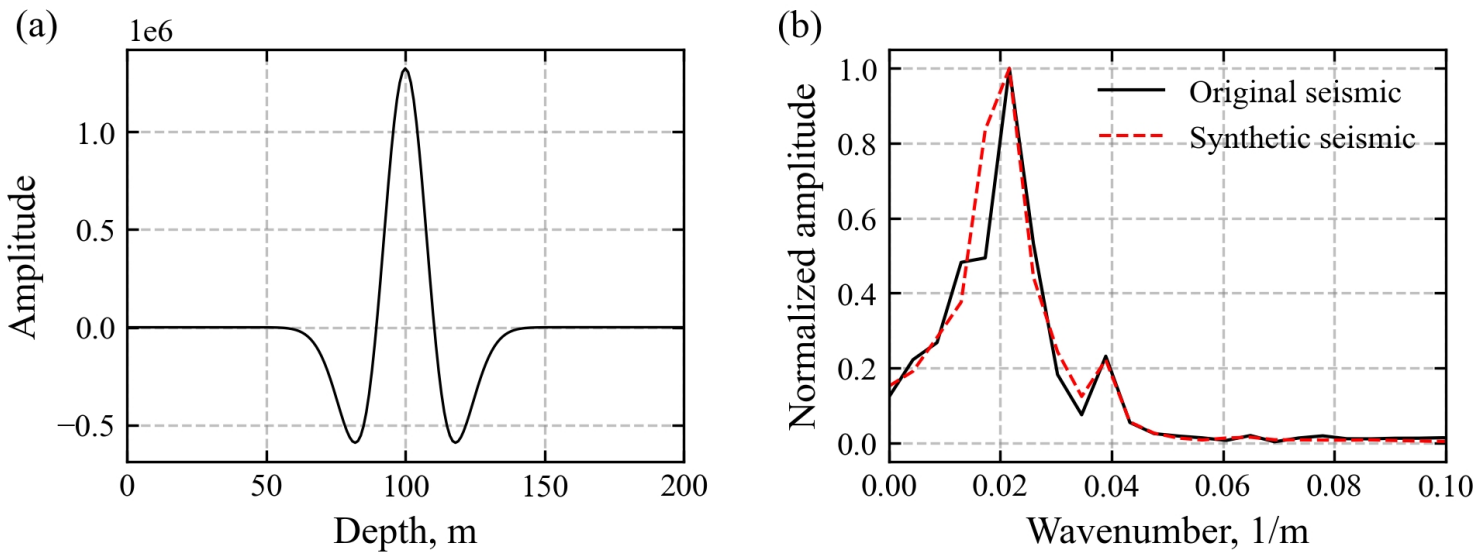

Fig. 16. Initial depth-domain wavelet and amplitude spectra: (a) estimated zero-phase wavelet; (b) normalized amplitude spectra of original (solid) and synthetic (dashed) traces.

The conventional SC-DTW method (Nio et al., 2024) is first applied to Well B for comparison. It performs a global, equal-length alignment: the reference trace is resampled onto the depth axis of the synthetic trace, and a Saeko–Chiba band with a half-bandwidth of 50 m constrains the warping path. Because the alignment is global and equal-length, the warping path is forced to start and end at the two boundaries of the traces, producing a forced match at both endpoints. The cumulative cost matrix and the resulting optimal path are shown in Fig. 17a, together with the resampled reference trace (Fig. 17b) and the synthetic trace (Fig. 17c).

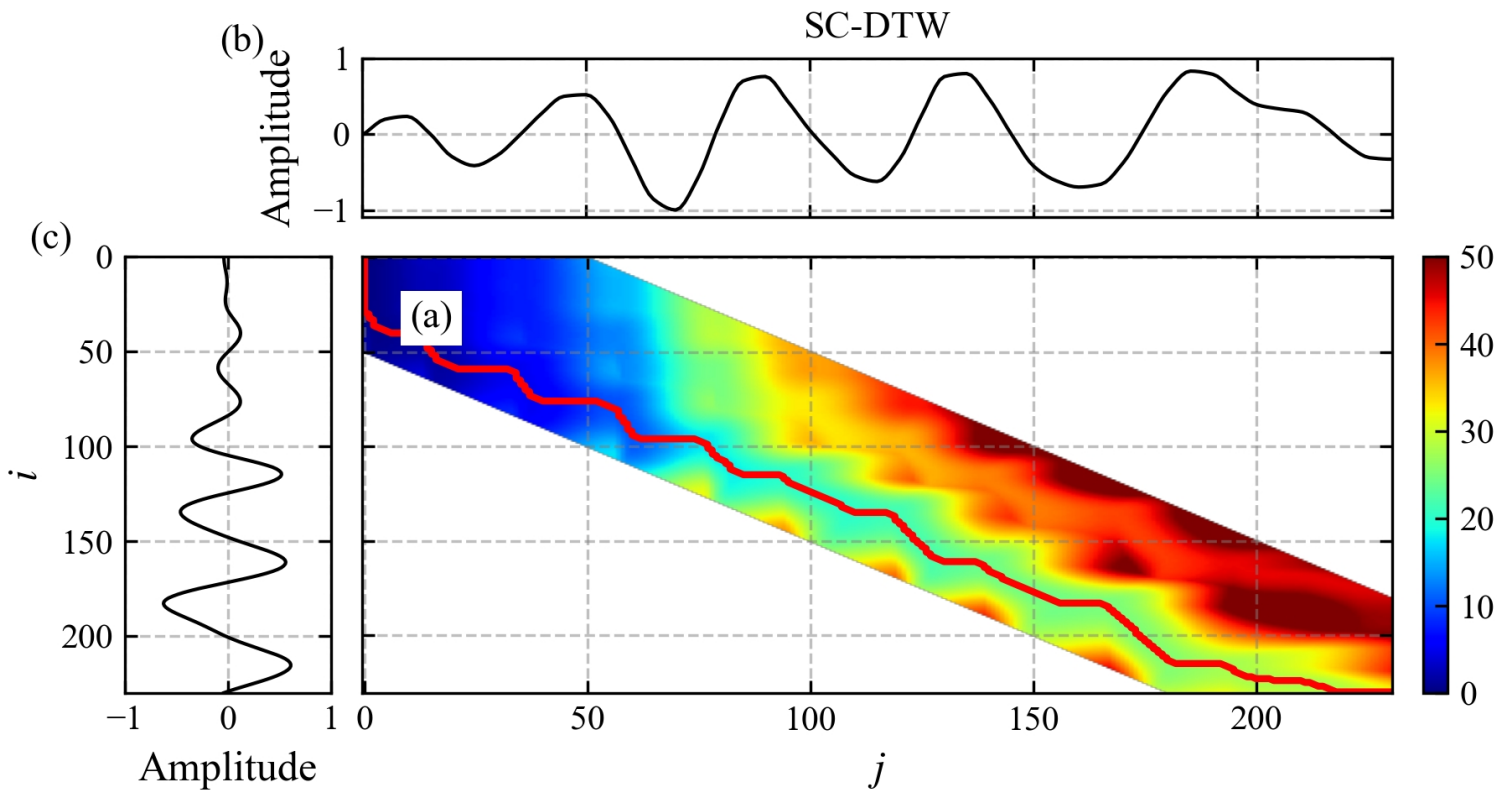

Fig. 17. SC-DTW (Nui et al., 2024) matching for Well B: (a) cumulative cost matrix and optimal path (red); (b) reference trace resampled to the synthetic depth axis; (c) synthetic trace. if and j are the sample indices of the synthetic and reference traces.

The proposed sub-DCsoft-DTW (with-depth) method is then applied to the same well under identical initial conditions. It formulates the tie as a subsequence alignment within a DC band, where the amplitude and depth differences are jointly penalized. The DC band is parameterized by $dl = 150$ samples and $dr = 240$ samples, the latter equal to the length of the well-log data. The softmax parameter is $\gamma = 0.1$, the depth weight is $\lambda = 0.2$, and the depth scale is $\sigma = 100$ m. Fig. 18a shows the cumulative cost curve, with the local minima marked by red dots. The candidate paths obtained by backtracking from these endpoints are shown in Fig. 18b, where all candidates are drawn in red. Their metrics are summarized in Table 8. According to the selection rule in Section 3.1, Path 1, which has the smallest AC (11.77) and $ADM_{max}$ (37 m) and an SR closest to unity (1.03), is selected. The endpoint of the selected path is marked by a red star in both Figs. 18a and 18b, and the path itself is highlighted by a thicker red line.

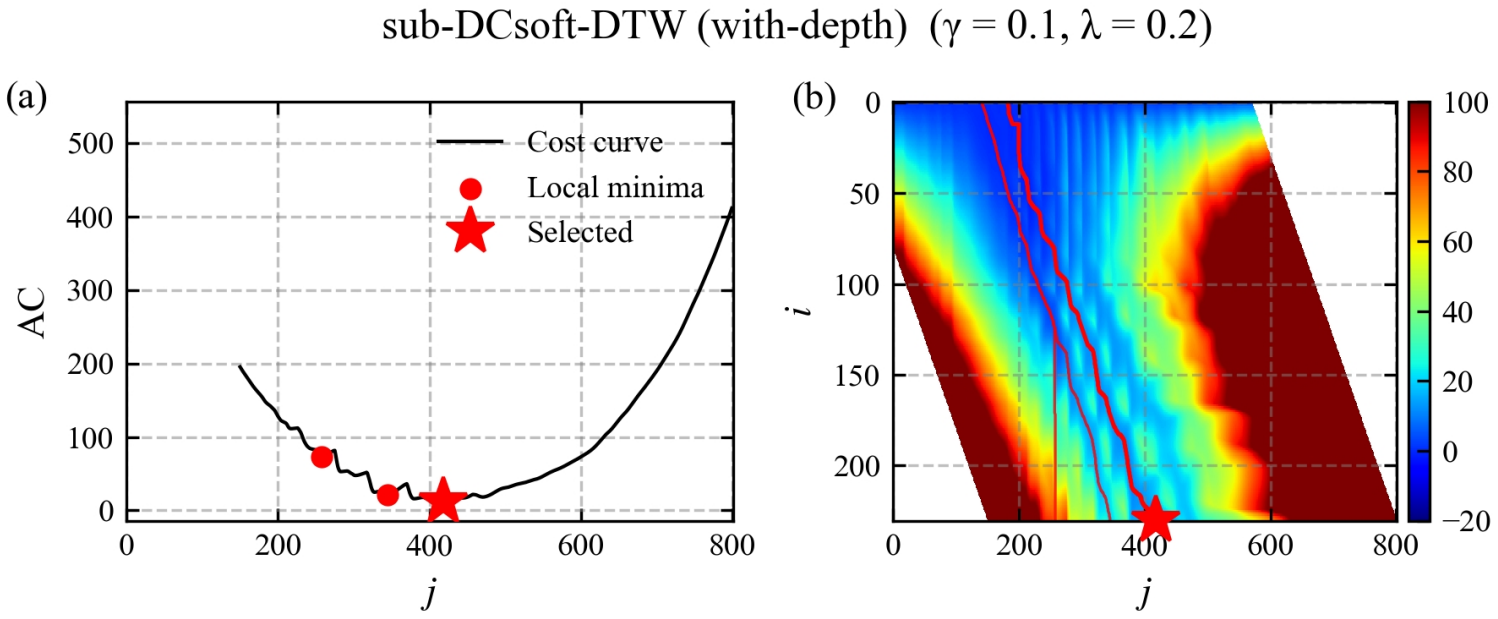

Fig. 18. sub-DCsoft-DTW (with-depth) for Well B: (a) cumulative cost curve with local minima (red dots) and the selected endpoint (red star); (b) cumulative cost matrix with candidate paths (white) and the selected path (red).

TABLE 8

Candidate path metrics for sub-DCsoft-DTW (with-depth) at Well B

| Path | EndIdx | AC | SR | $ADM_{ave}$ | $ADM_{max}$ |
| --- | --- | --- | --- | --- | --- |
| 1 | 418.00 | 11.77 | 1.03 | 25.52 | 37.00 |
| 2 | 345.00 | 21.47 | 0.89 | 67.66 | 83.00 |
| 3 | 258.00 | 72.65 | 0.51 | 65.02 | 72.00 |

Fig. 19 compares the matching and stretching results of the comparative method SC-DTW (Niu et al., 2024) and the proposed method sub-DCsoft-DTW (with-depth) at Well B. Thanks to the anchor interpolation method proposed in this study, SC-DTW discards the clearly erroneous forced matching at both endpoints; however, it still forces a match at the peaks and troughs between 3000 and 3100 m (Fig. 19a), leading to physically unreasonable jumps in the strain (Fig. 19b). In contrast, the matching result of sub-DCsoft-DTW (with-depth) is relatively smooth (Fig. 19c), without localized excessive stretching anomalies (Fig. 19d). Although its post-matching correlation coefficient (0.81) is lower than that of SC-DTW (0.95), after SPE (separate parameter estimation) wavelet updating (Zhang et al., 2022) (Fig. 20), sub-DCsoft-DTW (with-depth) achieves a better matching result (Fig. 20c). Overlaying the synthetic traces of both methods on the neighboring traces (Fig. 21a, b) further shows that the waveform and depth-matching results of sub-DCsoft-DTW (with-depth) are more consistent with the actual situation, and the localized jumping mapping relationship of SC-DTW between 3000 and 3100 m (blue curve in Fig. 21c) does not occur.

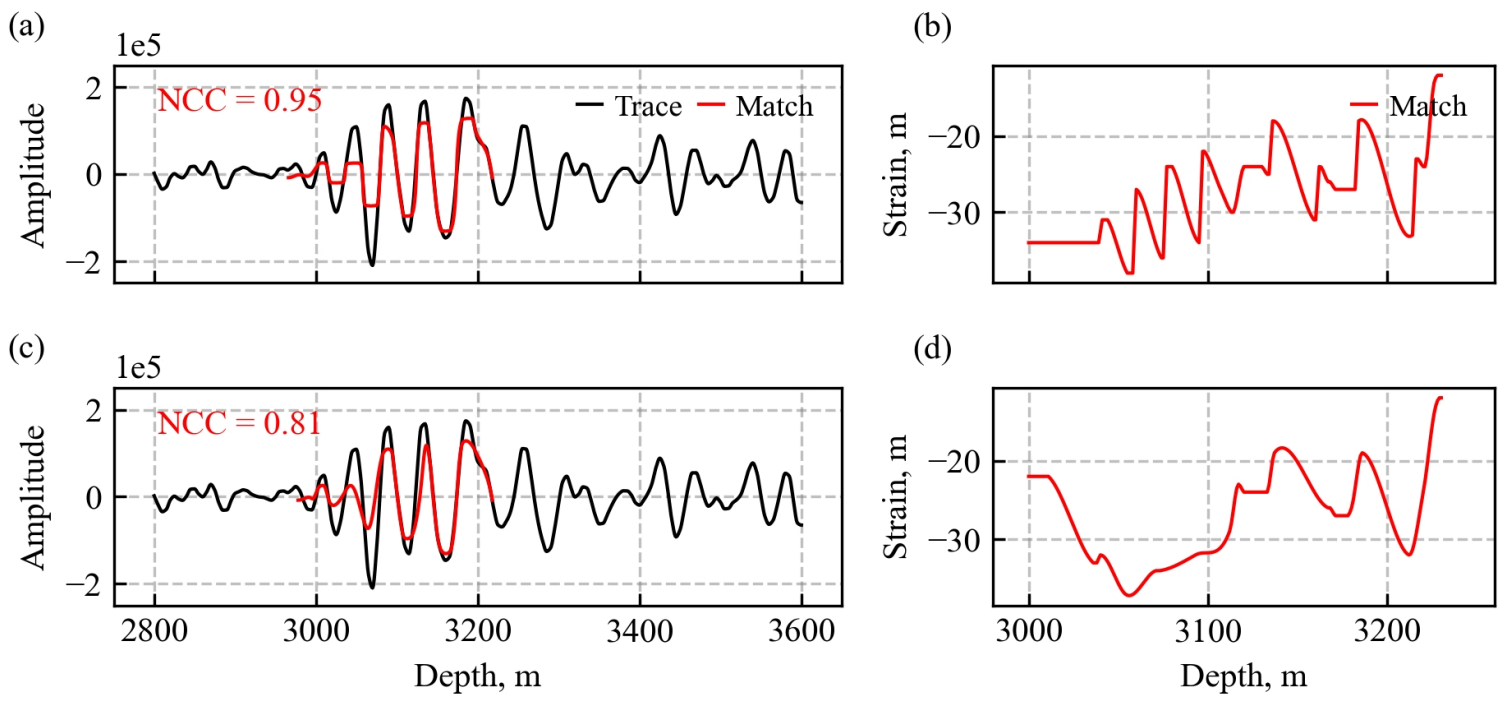

Fig. 19. Matching results for Well B: waveform comparison (left) and strain (right) for SC-DTW (a, b) and sub-DCsoft-DTW (with-depth) (c, d).

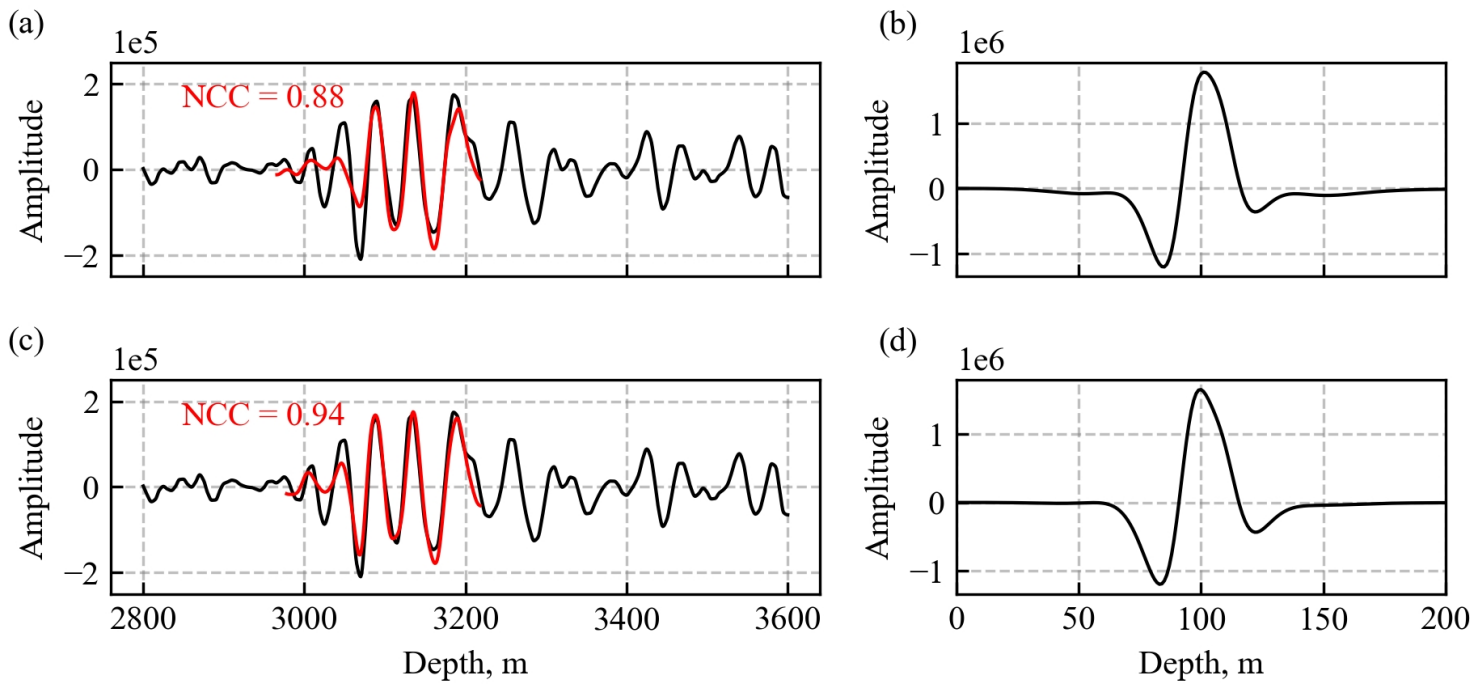

Fig. 20. Synthetic-to-seismic comparison (left) and SPE-updated wavelet (right) for SC-DTW (a, b) and sub-DCsoft-DTW (with-depth) (c, d).

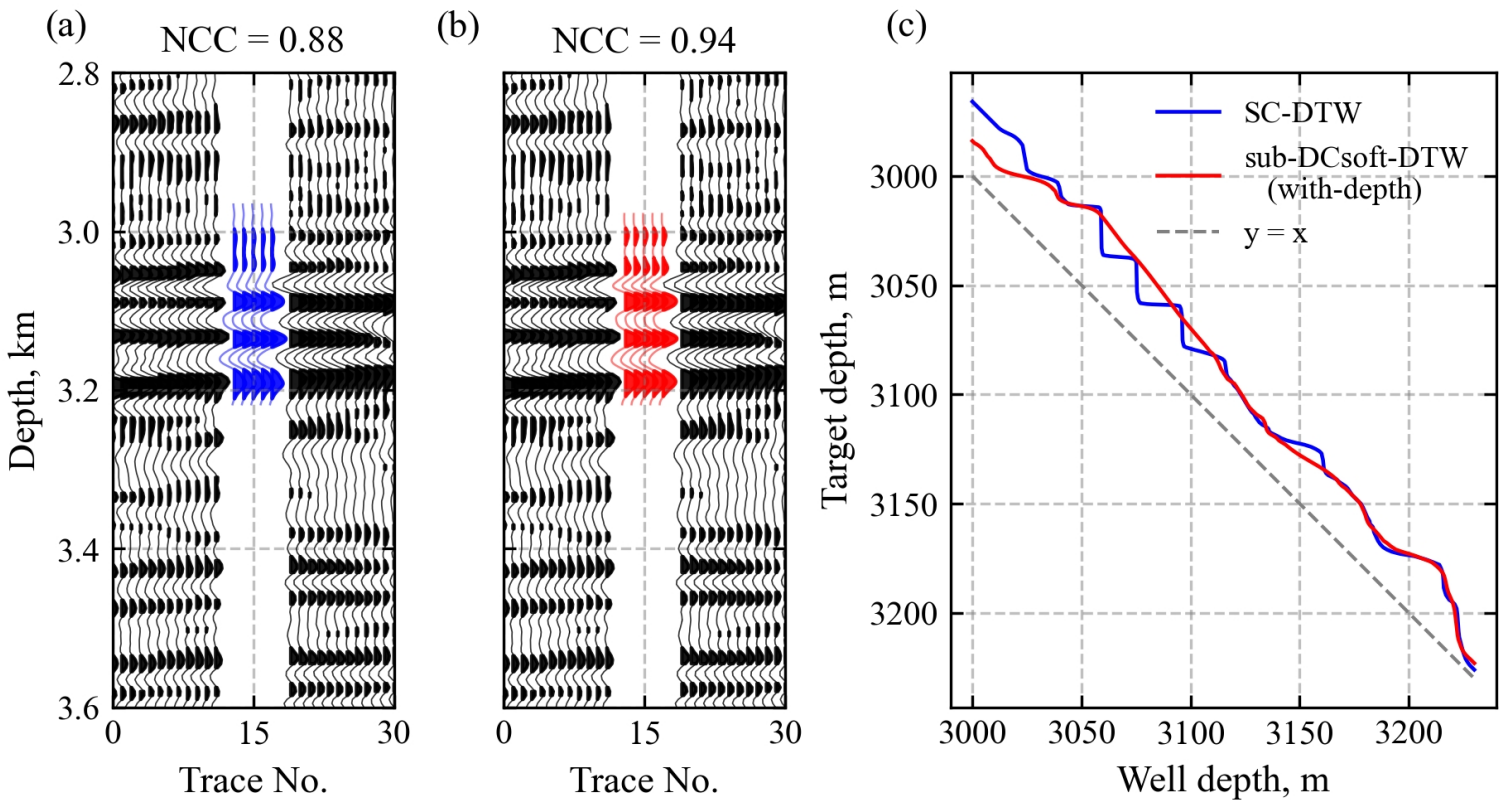

Fig. 21 Neighboring-trace wiggle display with the updated synthetic (red) for SC-DTW (a) and sub-DCsoft-DTW (with-depth) (b), and their depth-mapping curves (c).

After the workflow was validated on Well B, the same procedure was applied to the remaining five wells, with the parameters listed in Table 9. A few parameters were fine-tuned for Wells A and D ($\sigma = 50$ m for Well A and $\gamma = 0.2$ for Well D); all other parameters are identical for the six wells, and no further adjustment was made after the first run. A tighter constraint was imposed on the DC band ($dl = 150$, with $dr$ taken by default as the length of the well-log synthetic trace), while SC-DTW (Niu et al., 2024) used a 50 m constraint to accommodate the field data. Fig. 22 shows the waveform comparison for the other five wells. Each well underwent a single matching and wavelet-extraction step, and the synthetic traces of both methods are overlaid on the neighboring seismic traces (blue: SC-DTW; red: the proposed method). Both preserve a consistent trough-to-peak correspondence with the adjacent traces, yet the depth mapping in Fig. 23 shows that SC-DTW deviates locally and exhibits pronounced jumps where a forced match occurs (most clearly at 2900–3000 m in Well E and 3000–3100 m in Well B), whereas the proposed method yields a smooth and monotonic mapping. The stretch patterns of neighboring wells also share a broadly consistent direction, providing a qualitative but geologically meaningful check, since adjacent wells in the same area are expected to undergo similar depth distortion. All six mapping curves in Fig. 23 lie on the same side of the $y = x$ line, indicating a common offset across the work area rather than a well-specific effect. Since the method recovers relative rather than absolute depth shifts, this offset does not affect the tie but points to a systematic bias in the depth-migration velocity model, and thus serves as a quality indicator; differences in curve morphology reflect local geological variation.

Fig. 24 compares the NCC before and after SPE wavelet updating. Before updating, SC-DTW gives higher correlations at several wells, consistent with its global equal-length alignment, which optimizes overall waveform similarity by forcing a match over the whole trace at the cost of local displacement and jumps (Fig. 23a). The proposed method treats the tie as subsequence alignment: it selects the optimal endpoint within a constrained band, confines the depth correction to the logged interval, and penalizes implausible stretching through the depth term. Central to this behavior is the soft-minimum operator, which aggregates all candidate endpoints by smooth log-sum-exp weighting rather than committing to a single minimum as in hard-DTW; it therefore does not force the alignment onto individual peaks or troughs, yielding a smoother cost curve and more stable path selection under noise. Accordingly, we do not pursue an excessively high NCC at the initial matching stage, which would over-stretch the depth locally. After SPE updating, the NCC of the proposed method increases at every well, indicating that the re-extracted wavelet and the tied reflectivity are mutually consistent in depth, whereas SC-DTW remains stable or decreases slightly. This indicates that the proposed method achieves closer agreement between the tied logs and the seismic data after wavelet updating, while yielding a smooth depth mapping.

TABLE 9

Hyperparameters used for each well in the field-data application

| Well | $\gamma$ | $\lambda$ | $\sigma$ (m) | $dl$ | $dr$ | SC win (m) |
| --- | --- | --- | --- | --- | --- | --- |
| Well A | 0.1 | 0.2 | 50 | 150 | 242 | 50 |
| Well B | 0.1 | 0.2 | 100 | 150 | 231 | 50 |
| Well C | 0.1 | 0.2 | 100 | 150 | 222 | 50 |
| Well D | 0.2 | 0.2 | 100 | 150 | 159 | 50 |
| Well E | 0.1 | 0.2 | 100 | 150 | 240 | 50 |
| Well F | 0.1 | 0.2 | 100 | 150 | 209 | 50 |

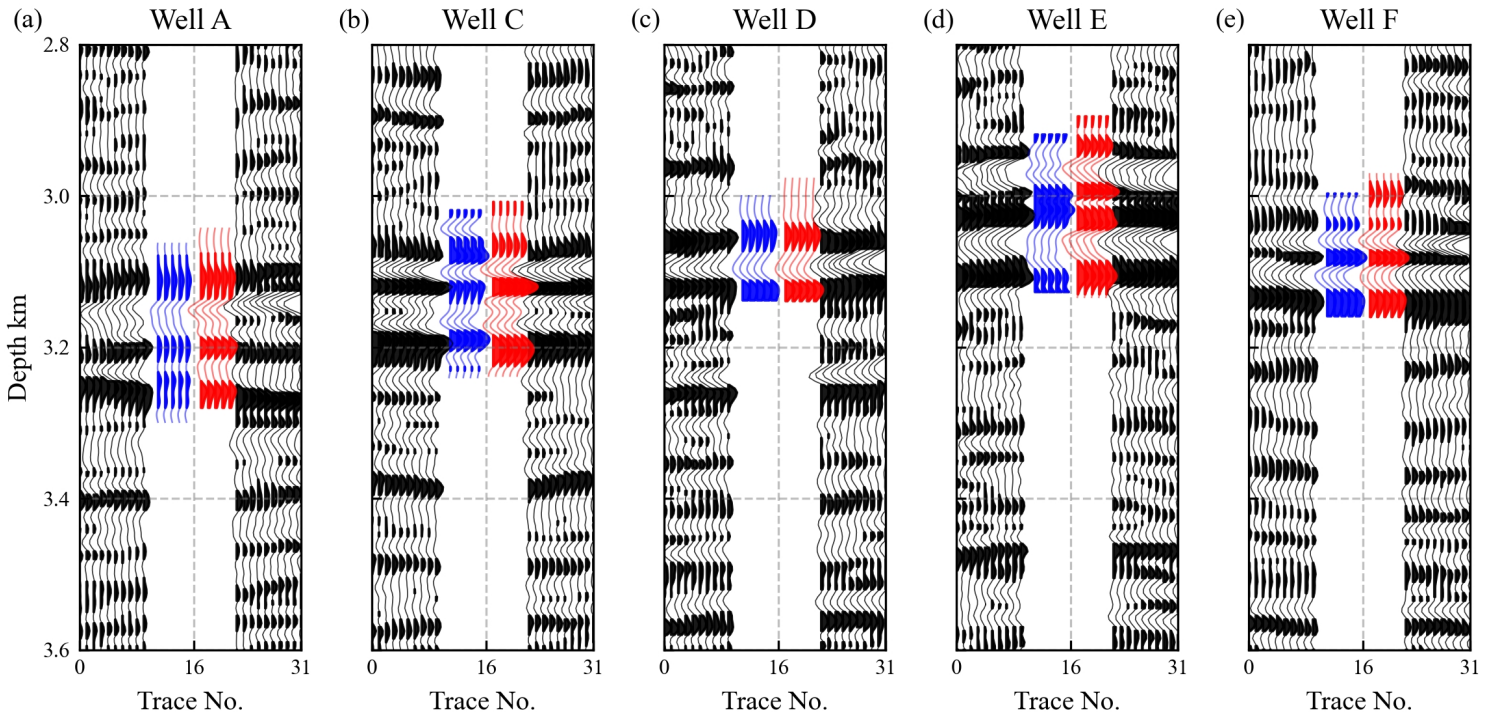

Fig. 22 Well-side waveform comparison for the five wells other than Well B: SC-DTW (blue) and sub-DCsoft-DTW (with-depth) (red) synthetics.

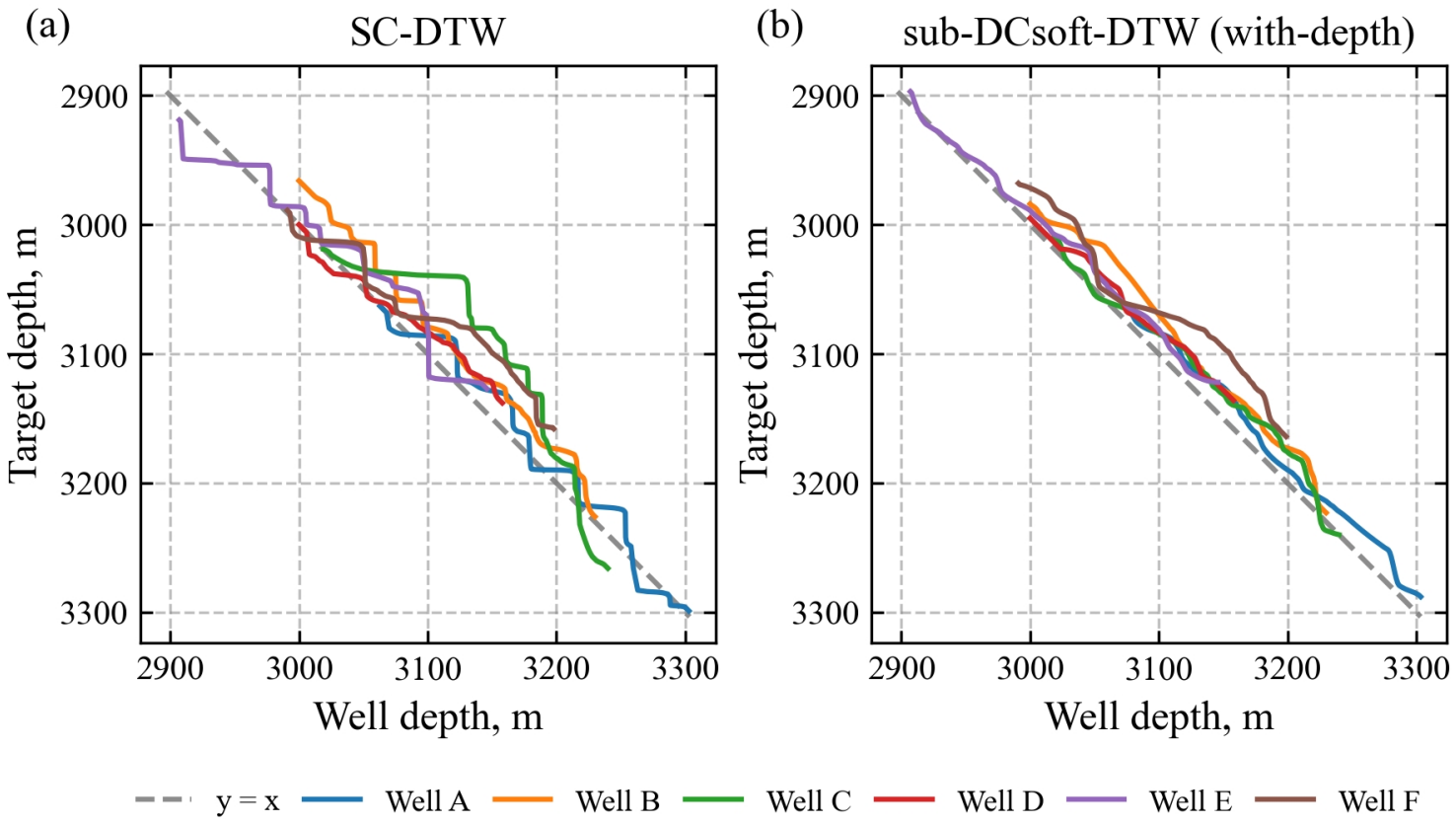

Fig. 23. Depth mapping of the six wells: (a) SC-DTW, (b) sub-DCsoft-DTW (with-depth); the y = x line represents identity mapping (no shift or stretching).

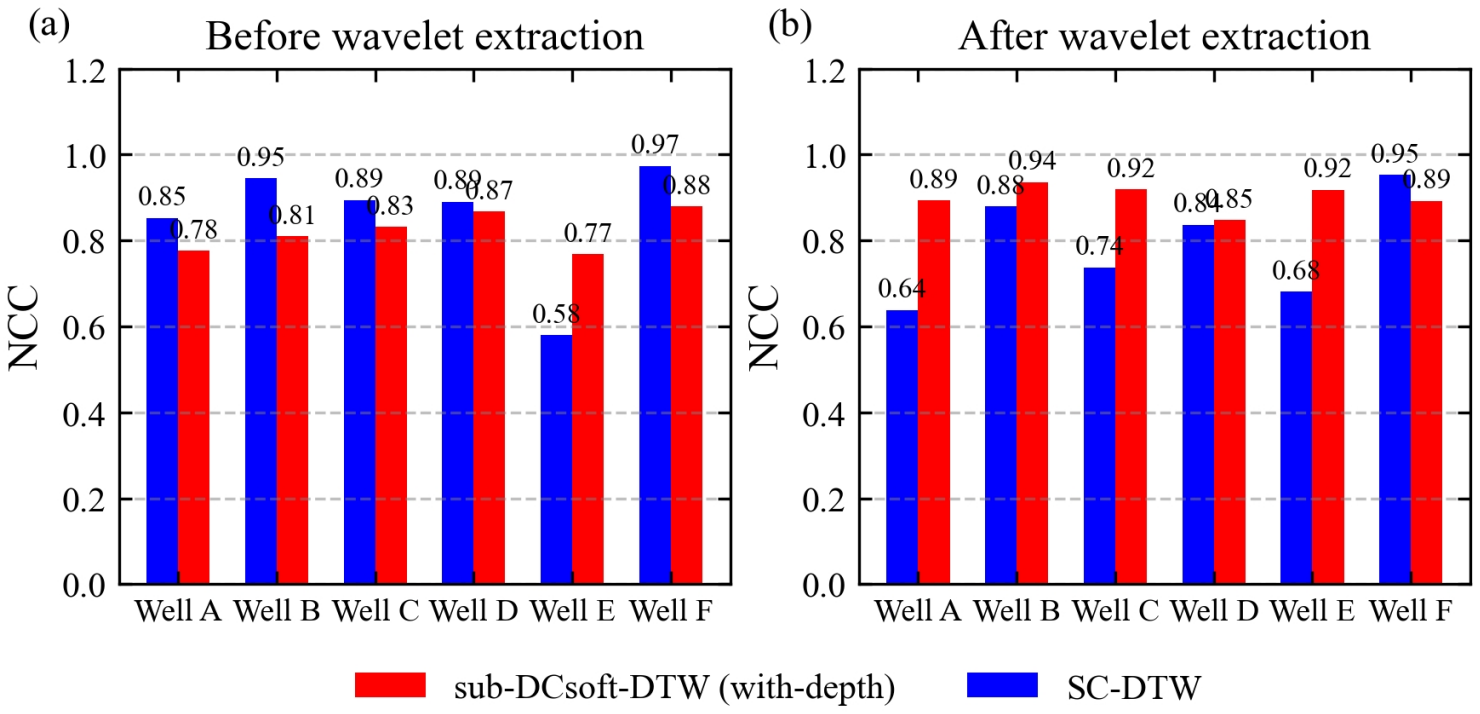

Fig. 24. NCC of the six wells before (a) and after (b) SPE wavelet updating: sub-DCsoft-DTW (with-depth) (red) and SC-DTW (blue).

## 5. Discussion

This paper adopts a multi-level optimization strategy: AC as the primary criterion, SR as the secondary one, and $\mathrm{AMD}_{\max}$ as a local constraint. AC is most sensitive to overall matching quality; when AC differences are small, SR further discriminates by assessing the reasonableness of global stretching; and $\mathrm{AMD}_{\max}$ constrains the worst-case anchor depth mismatch, since paths with similar AC may differ markedly in internal distortion. At high SNR with clear waveforms, AC and SR are usually sufficient; under strong noise or complex stratigraphy, $\mathrm{AMD}_{\max}$ prevents severe local distortions.

$\mathrm{AMD}_{\mathrm{ave}}$ and $\mathrm{AMD}_{\max}$ provide direct depth accuracy criteria under anchor constraints, though they are limited when no absolute depth reference exists. Conventional ties expect depth errors within tens of meters; when velocity modeling or depth migration is severely inaccurate, the initial deviation may reach 100 m or more. In such cases the proposed mapping should not be used directly for reservoir or horizon interpretation, but as an initial field or constraint for iterative migration velocity updates—an auxiliary velocity-model calibration rather than a final tie. Shifts beyond 100 m should be interpreted with geological priors to guide velocity corrections, not to replace horizon picking; systematic large shifts across several wells should prompt a review of the depth-domain migration velocity model.

In field applications the noise level is unknown, but the analysis in Section 3.2 shows that per-dataset tuning is unnecessary: $\gamma$ penalizes extreme values rather than requiring an exact choice, $\lambda$ balances waveform and depth terms, and $\sigma$ sets the admissible depth tolerance. Since the low-sensitivity region spans 20 to 1 dB and $\gamma = 0.1$ and 0.2 perform comparably, a single set of $\gamma = 0.1–0.2$, $\lambda \approx 0.2$, and $\sigma = 2–5$ times the maximum admissible stretch is adequate across practical noise levels, requiring only a post-tying check of the maximum stretch and depth-mapping curve.

## 6. Conclusions

Depth-domain seismic-well tying has long been challenged by the difficulty of representing depth-variant wavelets and the lack of automated, noise-robust matching procedures. In this work, we demonstrated that the synergistic integration of DVWS, sub-DCsoft-DTW, and SPE wavelet updating provides an effective solution to these problems.

On synthetic data, the proposed framework maintained stable matching accuracy and depth recovery at SNR levels of 5 dB and above, and remained effective even at 1 dB. On field data from six wells (Wells A–F) in the study area, the method yielded final NCCs above 0.85 at all wells, demonstrating consistent performance across the tested wells with a nearly uniform parameter set (only $\gamma$ at Well D and $\sigma$ at Well A were adjusted). All six wells share one work area, one stratigraphic framework, and a similar depth interval, so generalization to other basins or structurally more complex areas remains to be tested. These results suggest that the proposed method provides a practical solution for automated depth-domain seismic-well tying and holds potential for improving reservoir characterization and well–seismic integration. Future work will extend the validation to multiple basins and structurally more complex settings, extend the workflow from single-trace tying to three-dimensional or multi-trace joint calibration, investigate parameter-selection strategies, and quantify the computational gain from the DC band.

## Acknowledgments

This research was financially supported by the National Natural Science Foundation of China (No. 42374163) and the Key Program of Natural Science Foundation of Sichuan Province of China (No. 2026NSFSC1966). We sincerely thank the editor and the reviewers for their careful review and constructive comments, which greatly improve the clarity and quality of the manuscript.

## References

Berndt, D.J., Clifford, J., 1994. Using dynamic time warping to find patterns in time series. In: AAAI Workshop on Knowledge Discovery in Databases, pp. 359–370.

Cai, R., Sun, C., Yao, Z., et al., 2024. A depth-variant seismic wavelet extraction method for basis pursuit inversion with an impedance trend constraint. Geophysics 89 (3), R275–R286. https://doi.org/10.1190/geo2023-0255.1

Cai, S., Fang, F., Wang, Y., 2023. Nonstationary seismic–well tying with time-varying wavelets. Geophysics 88 (3), M145–M155. https://doi.org/10.1190/geo2022-0217.1

Cai, S., Wang, Y., Fang, F., 2022. Nonstationary seismic-well tie using dynamic time warping. In: 83rd EAGE Annual Conference and Exhibition. https://doi.org/10.3997/2214-4609.202210807

Cuturi, M., Blondel, M., 2017. Soft-DTW: a differentiable loss function for time-series. In: International Conference on Machine Learning (ICML), pp. 894–903. https://doi.org/10.48550/arXiv.1703.01541

Di, H., Abubakar, A., 2023. Automating seismic-well tie via self-supervised learning. Geophys. Prospect. 71

(4), 698–712. https://doi.org/10.1111/1365-2478.13333

Fomel, S., 2007. Local seismic attributes. Geophysics 72 (3), A29–A33. https://doi.org/10.1190/1.2437573

Fomel, S., Jin, L., 2009. Time-lapse image registration using the local similarity attribute. Geophysics 74 (2), A7–A11. https://doi.org/10.1190/1.3054136

Hale, D., 2006. Fast local cross-correlations of images. In: SEG International Exposition and Annual Meeting, pp. 3160–3164. https://doi.org/10.1190/1.2370185

Hale, D., 2009. A method for estimating apparent displacement vectors from time-lapse seismic images. Geophysics 74 (5), V99–V107. https://doi.org/10.1190/1.3184015

Hale, D., 2013. Dynamic warping of seismic images. Geophysics 78 (2), S105–S115. https://doi.org/10.1190/geo2012-0327.1

Hashemi, H., de Beukelaar, P., Beiranvand, B., Seiedali, M., 2017. Clustering seismic datasets for optimized facies analysis using a SSCSOM technique. In: 79th EAGE Conference & Exhibition, Paris, Tu B4 10. https://doi.org/10.3997/2214-4609.201700916

Herrera, R.H., van der Baan, M., 2012. Guided seismic-to-well tying based on dynamic time warping. In: SEG International Exposition and Annual Meeting, pp. 1–5. https://doi.org/10.1190/segam2012-0712.1

Herrera, R.H., van der Baan, M., 2014. A semiautomatic method to tie well logs to seismic data. Geophysics 79 (3), V47–V54. https://doi.org/10.1190/geo2013-0248.1

Jahanjooy, S., Hashemi, H., Bagheri, M., & Karam, D. B., 2025. Seismic-well tie using fuzzy properties of acoustic impedance in the dynamic time warping. Earth Science Informatics, 18, 205. https://doi.org/10.1007/s12145-025-01697-0

Li, M.C., Huang, X.R., Cao, W.P., et al., 2025. Automatic seismic-well tie based on cascaded matching optimization method. Front. Earth Sci. 13, 1547087. https://doi.org/10.3389/feart.2025.1547087

Li, Q.Z., Liu, Y., Xi, N.X., et al., 2025. Automatic seismic-well tie based on cross-correlation constraints and CNN-GRU network. Oil Geophys. Prospect. 60 (3), 564–575. https://doi.org/10.13810/j.cnki.issn.1000-7210.20240239

Margrave, G.F., Lamoureux, M.P., Henley, D.C., 2011. Gabor deconvolution: Estimating reflectivity by nonstationary deconvolution of seismic data. Geophysics 76 (3), W15–W30. https://doi.org/10.1190/1.3560167

Müller, M., 2007. Information Retrieval for Music and Motion. Berlin, Germany: Springer. https://doi.org/10.1007/978-3-540-74048-3

Muñoz, A., Hale, D., 2015. Automatic simultaneous multiple well ties. Geophysics 80 (5), IM45–IM51. https://doi.org/10.1190/geo2014-0449.1

Niu, C., Wang, J.H., Ye, Y.F., et al., 2024. Depth-domain well–seismic calibration method and application based on constrained dynamic warping. Appl. Geophys. 23 (1), 352–367. https://doi.org/10.1007/s11770-024-1094-7

Sakoe, H., Chiba, S., 1978. Dynamic programming algorithm optimization for spoken word recognition. IEEE Trans. Acoust. Speech Signal Process. 26 (1), 43–49. https://doi.org/10.1109/TASSP.1978.1163055

Santos, L.S.O., Lemos, J.B., Souza, P., et al., 2024. Automatic zero-phase wavelet estimation from seismic trace using a multilayer perceptron neural network: an application in a seismic well-tie. J. Appl. Geophys. 222, 105305. https://doi.org/10.1016/j.jappgeo.2024.105305

Stright, L., Bernhardt, A., Boucher, A., Mukerji, T., Derksen, R., 2009. Revisiting the use of seismic attributes as soft data for subseismic facies prediction: Proportions versus probabilities. The Leading Edge 28 (12), 1460–1468. https://doi.org/10.1190/1.3272701

White, R., Simm, R., 2003. Tutorial: good practice in well ties. First Break 21 (10), 75–83. https://doi.org/10.3997/1365-2397.21.10.25640

Wu, H., Li, Z., Liu, N., et al., 2022. Improved seismic well tie by integrating variable-size window resampling with well-tie net. J. Petrol. Sci. Eng. 208, 109368. https://doi.org/10.1016/j.petrol.2021.109368

Wu, X., Caumon, G., 2017. Simultaneous multiple well-seismic ties using flattened synthetic and real seismograms. Geophysics 82 (1), IM13–IM20. https://doi.org/10.1190/geo2016-0295.1

Zhang, J., Chen, X.H., Jiang, W., et al., 2022. Estimation of the depth-domain seismic wavelet based on velocity substitution and a generalized seismic wavelet model. Geophysics 87 (2), R213–R222. https://doi.org/10.1190/geo2020-0745.1

Zhang, R., Deng, Z., 2018. A depth variant seismic wavelet extraction method for inversion of poststack depth-domain seismic data. Geophysics 83 (6), R569–R579. https://doi.org/10.1190/geo2017-0816.1